\documentclass[11pt,a4paper]{article}

\usepackage[a4paper,top=25.4mm,bottom=27mm,left=27mm,right=27mm]{geometry}

\usepackage{fontspec}

\usepackage{amsmath,amssymb,amsthm,mathtools}
\usepackage{enumitem}
\usepackage{booktabs}
\usepackage{titlesec}
\usepackage{xcolor}
\usepackage{graphicx}
\usepackage{float}
\usepackage{caption}

\usepackage{setspace}
\usepackage{hyperref}

\hypersetup{
    colorlinks=true,
    linkcolor=black,
    citecolor=black,
    urlcolor=blue!45!black,
    pdfauthor={Darko Radovančević, Ljubiša Nešić},
    pdftitle={Canonical Analysis of a Two-Oscillator Representation
    of the Reissner--Nordström Black Hole T-Region}
}

\allowdisplaybreaks[2]

\titleformat{\section}
{\normalfont\large\bfseries}
{\thesection.}{0.65em}{}

\titleformat{\subsection}
{\normalfont\normalsize\bfseries}
{\thesubsection.}{0.55em}{}

\newcommand{\Lap}{\widetilde N}

\numberwithin{equation}{section}

\begin{document}

\begin{center}

{\Large\bfseries
Canonical Analysis of a Two-Oscillator Representation\\[2pt]
of the Reissner--Nordstr\"om Black Hole T-Region}\\[10pt]

{\normalsize
Darko Radovančević$^{1}$,
Ljubiša Nešić$^{2}$}\\[7pt]

{\small
$^{1}$University of Novi Sad,
Technical Faculty ``Mihajlo Pupin'' Zrenjanin,\\
Đure Đakovića 1A, 23000 Zrenjanin, Serbia\\[4pt]

$^{2}$University of Niš,
Faculty of Sciences and Mathematics,\\
Višegradska 33, 18106 Niš, Serbia
}\\[5pt]

{\small
\texttt{darko.radovancevic@uns.ac.rs}
}

\end{center}

\vspace{5pt}

\noindent\textbf{Abstract.}
The T-region of a nonextremal Reissner--Nordström black hole, whose geometry can be described by a homogeneous Kantowski--Sachs metric, is considered. Starting from the Einstein--Maxwell action with appropriate boundary terms, the Lagrangian of the model is derived and canonical analysis is carried out in the six-dimensional phase space for a fixed auxiliary integration interval and at fixed charge. Following an initial point canonical transformation, a non-point canonical transformation is constructed for nonzero charge using a type-2 generating function. In the corresponding sector of phase space, this transformation removes the explicit charge dependence from the Hamiltonian constraint, the canonical Hamiltonian, and the corresponding Lagrangian, while a boundary term in the action is identified. A second point transformation and lapse rescaling reduce the model to a system of two uncoupled harmonic oscillators of equal frequency, with the Hamiltonian constraint requiring their energies to be equal. The exact reconstruction of the Reissner--Nordström metric is demonstrated, and the interval of the evolution parameter corresponding to the black hole T-region is determined. The domain of validity of the oscillator representation is established, a special solution branch corresponding to the Bertotti--Robinson geometry is examined, and the mass function is analyzed, with clarification of the physical meaning of the resulting oscillators. It is shown that the model in the regular sector of phase space has only one physical degree of freedom, corresponding to a local canonical pair consisting of the mass function and its conjugate momentum.


\section{Introduction}

This paper examines the T-region of a nonextremal Reissner--Nordström black hole, namely the spacetime region between the outer event horizon and the inner (Cauchy) horizon, where the radial coordinate is timelike. The metric of this region can be expressed in the homogeneous Kantowski--Sachs form, which allows its dynamics to be studied within a minisuperspace model derived from the Einstein--Maxwell action.

Hamiltonian analysis of spherically symmetric gravitational systems was carried out for the Schwarzschild black hole by Kuchař \cite{Kuchar}, and for the Reissner--Nordström--anti-de Sitter black hole by Louko and Winters-Hilt \cite{Louko}. Oscillator representations of the Schwarzschild black hole interior have also been investigated \cite{JalalzadehVakili,DjordjevicNesicRadovancevic}. The minisuperspace model of the Reissner--Nordström black hole has also been studied using conditional symmetries \cite{Christodoulakis}, while affine quantization of its T-region was considered in Ref.~\cite{BajandVakili2026}. Sano and Yokokura demonstrated the possibility of simplifying the Hamiltonian constraints of two spherically symmetric minisuperspace models with matter fields by means of canonical transformations \cite{SanoYokokura}. These studies provide a relevant theoretical framework for investigating the oscillator representation of the Reissner--Nordström black hole T-region and determining its domain of validity.

In this paper, we start from the Einstein--Maxwell action with appropriate gravitational and electromagnetic boundary terms and the Kantowski--Sachs metric used to describe the Reissner--Nordström black hole T-region. By applying Routh reduction to the electromagnetic variable at fixed charge, we derive and analyze the Lagrangian of the model, generalized momenta, the Hamiltonian, and the Hamiltonian constraint. Through a sequence of canonical transformations and corresponding redefinitions of the lapse function, we remove the explicit charge dependence from the Hamiltonian constraint and obtain an oscillator--ghost-oscillator (OGO) representation of the model in the appropriate sector of phase space\footnote{An OGO system consists of two harmonic oscillators whose energies enter the canonical Hamiltonian with opposite signs. In the model considered here, the Hamiltonian constraint requires their energies to be equal.}.

The exact canonical construction of the two-oscillator OGO representation, together with the determination of its domain of validity and verification of the reconstruction of the original Reissner--Nordström metric from the oscillator variables, constitutes the main result of this paper. In addition, we identify a special Bertotti--Robinson solution branch that is not covered by the canonical transformation under consideration. We define and analyze the mass function and determine the dimension of the reduced phase space. We explicitly construct a local canonical pair corresponding to the only physical degree of freedom of the model in the regular sector of phase space at fixed charge and for a fixed auxiliary integration interval, and examine the physical meaning of its elements.

\section{Geometry and the Lagrangian of the Model}

We consider the Reissner--Nordström solution of the Einstein--Maxwell equations, characterized by mass $M$ and charge $Q$, which, in geometrized units $G=c=4\pi\varepsilon_0=1$, satisfy $M>|Q|$ (the nonextremal case). The metric function of this solution and the radii of the outer event horizon and the inner (Cauchy) horizon are given by \cite{Poisson2004,GriffithsPodolsky2009}
\begin{equation}
f(r)=1-\frac{2M}{r}+\frac{Q^2}{r^2},
\qquad
r_\pm=M\pm\sqrt{M^2-Q^2}.
\label{eq:rnhorizons}
\end{equation}
For $Q\neq 0$, both horizons have positive radii, while the limiting case $Q=0$ corresponds to the Schwarzschild solution. The Reissner--Nordström metric in standard coordinates takes the form \cite{Poisson2004,GriffithsPodolsky2009}
\begin{equation}
ds^2=-f(r)\,dt^2+\frac{dr^2}{f(r)}
+r^2d\Omega^2,
\label{eq:rnmetric}
\end{equation}
where $d\Omega^2=d\theta^2+\sin^2\theta\,d\varphi^2$. In the region $r_-<r<r_+$, referred to as the T-region, we have $f(r)<0$, so that the radial coordinate $r$ is timelike, while the coordinate $t$ is spacelike. Introducing the function $F(r)=-f(r)>0$ and the coordinates $\tau=r$, $z=t$, the metric \eqref{eq:rnmetric} takes the Kantowski--Sachs form
\begin{equation}
ds^2=-N^2(\tau)d\tau^2+
A^2(\tau)dz^2+B^2(\tau)d\Omega^2,
\label{eq:ks}
\end{equation}
where the lapse function $N(\tau)$, the function $A(\tau)$, and the areal radius $B(\tau)$ are, in this particular case, respectively given by
\begin{equation}
N(\tau)=\frac{1}{\sqrt{F(\tau)}}>0,\qquad
A(\tau)=\sqrt{F(\tau)}>0,\qquad
B(\tau)=\tau>0.
\label{eq:mf}
\end{equation}
In what follows, we treat $N(\tau)$, $A(\tau)$, and $B(\tau)$ as independent positive metric functions of the evolution parameter $\tau$.

With the signature $(-+++)$, we start from the Einstein--Maxwell action supplemented by the appropriate boundary terms,
\begin{equation}
\begin{aligned}
&S_{\mathrm{EM}}=S_{\mathrm{EH}}+S_{\mathrm{M}}
+S_{\mathrm{GHY}}+S_{\mathrm{em,bnd}}\\
&=\frac{1}{16\pi}\int_{\mathcal M}\!
d^4x\,\sqrt{-g}\,{}^{(4)}R
-\frac{1}{16\pi}\int_{\mathcal M}\!
d^4x\,\sqrt{-g}\,
F_{\mu\nu}F^{\mu\nu}
+\frac{1}{8\pi}
\int_{\partial\mathcal M}\!
d^3x\,\sqrt{|h|}\,\varepsilon K
+S_{\mathrm{em,bnd}},
\end{aligned}
\label{eq:action}
\end{equation}
where $S_{\mathrm{GHY}}$ is the Gibbons--Hawking--York boundary term \cite{GibbonsHawking}, and $S_{\mathrm{em,bnd}}$ is the electromagnetic boundary term.  When integrating over the spatial coordinates in the previous expression, we restrict the integration along the $z$-coordinate to a fixed auxiliary interval of length $\ell$.

We first consider the Einstein--Hilbert term $S_{\mathrm{EH}}$ in the total action \eqref{eq:action}. For the Kantowski--Sachs metric \eqref{eq:ks}, we obtain $\sqrt{-g}=NAB^2\sin\theta$, while the four-dimensional scalar curvature can be expressed as
\begin{equation}
\begin{aligned}
\,{^{(4)}\!R}=\frac{2}{NA}\frac{d}{d\tau}
\left(\frac{\dot A}{N}\right)
+\frac{4}{NAB}\frac{d}{d\tau}
\left(\frac{A\dot B}{N}\right)+\frac{2}{B^2}
+\frac{2\dot B^2}{N^2B^2}.
\end{aligned}
\label{eq:scalarcurvature}
\end{equation}
After integrating the Einstein--Hilbert term $S_{\mathrm{EH}}$ over the spatial coordinates and isolating the total derivatives with respect to $\tau$, we obtain the Lagrangian
\begin{equation}
 L_{\mathrm{EH}}=\ell\left[-\frac{B\dot A\dot B}{N}
 -\frac{A\dot B^2}{2N}+\frac{NA}{2}
 +\frac{d}{d\tau}\left(\frac{B^2\dot A}{2N}+\frac{AB\dot B}{N}\right)\right].
 \label{eq:leh}
\end{equation}

We consider a region of Lorentzian spacetime bounded by two three-dimensional spacelike hypersurfaces, $\Sigma_1:\tau=\tau_1$ and $\Sigma_2:\tau=\tau_2$, with $r_-<\tau_1<\tau_2<r_+$. The outward-pointing unit normal four-vectors to these hypersurfaces and the corresponding traces of the extrinsic curvature tensor $K_{ik}$ are, respectively, given by
\begin{equation}
n^\mu_\pm=\left(\pm\frac{1}{N},0,0,0\right),
\qquad
K_\pm=\pm\left(
\frac{\dot A}{NA}+\frac{2\dot B}{NB}
\right),
\end{equation}
where the minus sign corresponds to the hypersurface $\Sigma_1$, and the plus sign to $\Sigma_2$. For both hypersurfaces, $\varepsilon=n_\mu n^\mu=-1$, while, according to \eqref{eq:ks}, the determinant of the induced metric tensor $h_{ik}$ of the spatial three-geometry is $h=A^2B^4\sin^2\theta$, giving $\sqrt{h}=AB^2\sin\theta$. In the variational procedure, we keep the components $h_{ik}$ on the hypersurfaces $\Sigma_1$ and $\Sigma_2$ fixed. From the preceding expressions, we obtain the Gibbons--Hawking--York boundary term
\begin{equation}
S_{\mathrm{GHY}}
=-\ell\left[
\frac{B^2\dot A}{2N}
+\frac{AB\dot B}{N}
\right]_{\tau_1}^{\tau_2},
\label{eq:ghy}
\end{equation}
which cancels the boundary contribution arising from the total derivative with respect to $\tau$ in the expression \eqref{eq:leh} for the Einstein--Hilbert Lagrangian\footnote{For the metric \eqref{eq:ks}, the extrinsic curvature tensor $K_{ik}$ on the lateral timelike hypersurfaces $z=\mathrm{const.}$ vanishes, so these hypersurfaces do not contribute an additional Gibbons--Hawking--York boundary term. The lateral hypersurfaces intersect the hypersurfaces $\Sigma_1$ and $\Sigma_2$ orthogonally, and this orthogonality is preserved under variations of the metric \eqref{eq:ks}. Hence, according to the expression for the joint terms given in Ref.~\cite{LehnerEtAl2016}, these terms also make no contribution to the Einstein--Maxwell action
\eqref{eq:action}.}.

In the coordinates $\tau=r$ and $z=t$, introduced in the T-region of the Reissner--Nordstr\"om black hole, for a model with a purely electric field, we choose the electromagnetic four-potential in the form
\begin{equation}
\mathcal A_\mu=(\mathcal A_\tau,\mathcal A_z,
\mathcal A_\theta,\mathcal A_\varphi)
=(0,\Phi(\tau),0,0),
\end{equation}
where $\mathcal A_\tau=0$ corresponds to a local gauge choice, and $\Phi(\tau)$ is a scalar function of the evolution parameter $\tau$, whose explicit form for the particular Reissner--Nordström solution will be determined below from Gauss's law. With this choice of $\mathcal A_\mu$, the only independent nonzero component of the electromagnetic field strength tensor $F_{\mu\nu}=\partial_\mu\mathcal A_\nu-\partial_\nu\mathcal A_\mu$ is
\begin{equation}
F_{\tau z}
=\partial_\tau\mathcal A_z
-\partial_z\mathcal A_\tau
=\dot\Phi,
\end{equation}
with $F_{z\tau}=-F_{\tau z}$. In the black hole T-region under consideration, the coordinate $\tau=r$ decreases toward the future. We choose a local orthonormal frame with a future-directed timelike basis four-vector, such that its unit basis vectors are
$e_{\hat\tau}^{\mu}=(-1/N,0,0,0)$,
${e_{\hat z}^{\mu}=(0,1/A,0,0)}$,
$e_{\hat\theta}^{\mu}=(0,0,1/B,0)$, and
$e_{\hat\varphi}^{\mu}=(0,0,0,1/(B\sin\theta))$.
Since the electric field four-vector is given by $E_\mu=F_{\mu\nu}e_{\hat\tau}^{\nu}$, we obtain
\begin{equation}
E_{\hat z}=F_{\hat z\hat\tau}
=e_{\hat z}^{\mu}F_{\mu\nu}e_{\hat\tau}^{\nu}
=\frac{\dot{\Phi}}{NA},
\end{equation}
while the remaining components of $E_\mu$ in this frame vanish. If we choose the orientation of the sphere $S^2$, defined by constant values of the coordinates $\tau$ and $z$, in accordance with the direction of the unit spacelike vector $e_{\hat z}^{\mu}$, normal to that sphere, then Gauss's law gives
\begin{equation}
Q=\frac{1}{4\pi}\oint_{S^2}E_{\hat z}\,d S=\frac{1}{4\pi}\int_0^{2\pi}\!d\varphi\int_0^\pi\!d\theta\,
\frac{\dot\Phi}{NA}B^2\sin\theta=\frac{B^2\dot\Phi}{NA}.
\label{eq:charge}
\end{equation}

The Maxwell action and the corresponding Lagrangian are then, respectively,
\begin{equation}
S_{\mathrm M}=-\frac{1}{16\pi}
\int_{\mathcal M}d^4x\,\sqrt{-g}\,
F_{\mu\nu}F^{\mu\nu}=\ell\int d\tau\,\frac{B^2\dot\Phi^2}{2NA},\qquad L_{\mathrm{em}}
=\ell\frac{B^2\dot\Phi^2}{2NA}.
 \label{eq:emlagrangian}
\end{equation}
Since $\frac{\partial L_{\mathrm{em}}}{\partial\Phi}=0$, the Euler--Lagrange equation $\frac{d}{d\tau}
\left(\frac{\partial L_{\mathrm{em}}}{\partial\dot\Phi}\right)-\frac{\partial L_{\mathrm{em}}}{\partial\Phi}=0$
implies conservation of the corresponding generalized momentum
\begin{equation}
p_\Phi=\frac{\partial L_{\mathrm{em}}}{\partial\dot{\Phi}}=\ell\frac{B^2\dot\Phi}{NA}=\mathrm{const.},
 \label{eq:momentum1}
\end{equation}
which, in view of \eqref{eq:charge}, is related to the charge as follows:
\begin{equation}
p_\Phi=\ell Q\quad\rightarrow\quad\dot\Phi=\frac{NAQ}{B^2}.
\label{eq:pQ}
\end{equation}
Since $\ell$ is constant, conservation of charge $Q$ also follows from \eqref{eq:momentum1} and \eqref{eq:pQ}. In the model at \emph{fixed charge} $Q$, direct substitution of $\dot\Phi$ from the preceding expression into $L_{\mathrm{em}}$ from \eqref{eq:emlagrangian} does not yield the correct electromagnetic contribution to the Lagrangian of the model. Indeed, the variation of the Maxwell action $S_{\mathrm M}$ over the interval $[\tau_1,\tau_2]$ contains the boundary term $[p_\Phi\,\delta\Phi]_{\tau_1}^{\tau_2}$. According to \eqref{eq:pQ}, at fixed $Q$ the generalized momentum $p_\Phi$ is also fixed, so the boundary condition $\delta p_\Phi(\tau_1)=\delta p_\Phi(\tau_2)=0$ holds at the endpoints of the interval. Since the boundary values of $\Phi$ are not fixed in this case, the variations $\delta\Phi(\tau_1)$ and $\delta\Phi(\tau_2)$ need not vanish, and the boundary term is generally nonzero. To make the variational principle consistent with $\delta p_\Phi(\tau_1)=\delta p_\Phi(\tau_2)=0$, we add the electromagnetic boundary term $S_{\mathrm{em,bnd}}=-[p_\Phi\Phi]_{\tau_1}^{\tau_2}$ to the Maxwell action, so that the total boundary contribution to the variation of the action becomes
\begin{equation}
[p_\Phi\delta\Phi-\delta(p_\Phi\Phi)]_{\tau_1}^{\tau_2}
=-[\Phi\delta p_\Phi]_{\tau_1}^{\tau_2}
=0.
\label{eq:em_boundary_variation}
\end{equation}
For the model with constant $p_\Phi=\ell Q$, we have
\begin{equation}
S_{\mathrm{em,bnd}}
=-\int_{\tau_1}^{\tau_2}
\frac{d(p_\Phi\Phi)}{d\tau}\,d\tau
=-\int_{\tau_1}^{\tau_2}p_\Phi\dot\Phi\,d\tau,
\label{eq:em_boundary_fixed_charge}
\end{equation}
so that adding this boundary term to the Maxwell action corresponds to the Routh transformation, which yields
\begin{equation}
L_{\mathrm{em},Q}
=L_{\mathrm{em}}-p_\Phi\dot\Phi
=-\ell\frac{NAQ^2}{2B^2}.
\label{eq:routh}
\end{equation}

Therefore, taking into account \eqref{eq:leh}, \eqref{eq:ghy}, and \eqref{eq:routh}, we obtain the total Lagrangian of the model at fixed charge $Q$ for the region between the outer event horizon and the Cauchy horizon of the Reissner--Nordström black hole:
\begin{equation}
 L_Q=\ell\left[-\frac{B\dot A\dot B}{N}-\frac{A\dot B^2}{2N}
 +\frac{NA}{2}\left(1-\frac{Q^2}{B^2}\right)\right].
 \label{eq:LQ}
\end{equation}

For the particular Reissner--Nordström solution, the metric functions \eqref{eq:mf} satisfy $NA=1$ and $B=\tau=r$. Equation \eqref{eq:charge} then gives
\begin{equation}
\frac{d\Phi}{dr}=\frac{Q}{r^2}
\quad\longrightarrow\quad
\Phi(r)=-\frac{Q}{r}+C,
\label{eq:QPhi}
\end{equation}
where $C$ is an arbitrary constant\footnote{Although the function $\Phi(r)$ has the Coulomb form, in the T-region under consideration it represents the spatial component $\mathcal A_z$ of the electromagnetic four-potential $\mathcal A_\mu$, rather than an electrostatic scalar potential, since the coordinate $z=t$ is spacelike in this region.}.

\section{Equations of Motion and the Hamiltonian}

Varying the Lagrangian \eqref{eq:LQ} with respect to the functions $N$, $A$, and $B$, we obtain the following Euler--Lagrange equations, respectively:
\begin{gather}
\frac{B\dot A\dot B}{N^2}
+\frac{A\dot B^2}{2N^2}
+\frac A2\left(1-\frac{Q^2}{B^2}\right)=0,
\label{eq:constraintvel}\\*
B\ddot B+\frac12\dot B^2
-B\dot B\frac{\dot N}{N}
+\frac{N^2}{2}\left(1-\frac{Q^2}{B^2}\right)=0,
\label{eq:eomA}\\*
B\ddot A+\dot A\dot B+A\ddot B
-\frac{\dot N}{N}(B\dot A+A\dot B)
+\frac{N^2AQ^2}{B^3}=0.
\label{eq:eomB}
\end{gather}

The generalized momenta conjugate to the functions $N$, $A$, and $B$ are, respectively,
\begin{equation}
p_N=\frac{\partial L_Q}{\partial\dot N}=0,\qquad
p_A=\frac{\partial L_Q}{\partial\dot A}
=-\ell\frac{B\dot B}{N},\qquad
p_B=\frac{\partial L_Q}{\partial\dot B}
=-\ell\frac{B\dot A+A\dot B}{N},
\label{eq:momentum}
\end{equation}
where $p_N=0$ is the primary Dirac constraint, which in the Hamiltonian formalism is written as the \textit{weak equality} $p_N\approx0$. Then, using expressions \eqref{eq:LQ} and \eqref{eq:momentum}, we obtain the canonical Hamiltonian
\begin{equation}
\begin{aligned}
H&=p_N\dot N+p_A\dot A+p_B\dot B-L_Q\\
&=-\ell\left[
\frac{B\dot A\dot B}{N}
+\frac{A\dot B^2}{2N}
+\frac{NA}{2}
\left(1-\frac{Q^2}{B^2}\right)
\right]\\
&=N\left[
-\frac{p_Ap_B}{\ell B}
+\frac{Ap_A^2}{2\ell B^2}
-\frac{\ell A}{2}
\left(1-\frac{Q^2}{B^2}\right)
\right]=N\mathcal C_{AB},
\end{aligned}
\label{eq:hamiltonian}
\end{equation}
where
\begin{equation}
\begin{aligned}
\mathcal C_{AB}
&=-\ell\left[
\frac{B\dot A\dot B}{N^2}
+\frac{A\dot B^2}{2N^2}
+\frac{A}{2}\left(1-\frac{Q^2}{B^2}\right)
\right]\\
&=-\frac{p_Ap_B}{\ell B}
+\frac{Ap_A^2}{2\ell B^2}
-\frac{\ell A}{2}
\left(1-\frac{Q^2}{B^2}\right).
\end{aligned}
\label{eq:HAB}
\end{equation}
The total Hamiltonian then takes the form
\begin{equation}
H_T=H+{\lambda_N}\cdot{p_N}=N\mathcal C_{AB}+{\lambda_N}\cdot{p_N},
\label{eq:totalhamiltonian}
\end{equation}
where $\lambda_N=\lambda_N(\tau)$ is an arbitrary Lagrange multiplier associated with the primary constraint $p_N\approx 0$. Requiring the primary constraint $p_N\approx0$ to be preserved during the dynamical evolution of the system gives
\begin{equation}
\dot p_N=\{p_N,H_T\}=\{p_N,H\}=-\frac{\partial H}{\partial N}=-\mathcal C_{AB}\approx0,
\end{equation}
which yields the secondary Dirac constraint (the Hamiltonian constraint)
\begin{equation}
\mathcal C_{AB}\approx0 \quad\rightarrow\quad H=N\mathcal C_{AB}\approx0.
\label{eq:hamconstraint}
\end{equation}
The constraint $\mathcal C_{AB}\approx0$ represents the Hamiltonian form of equation \eqref{eq:constraintvel}, obtained by varying the Lagrangian \eqref{eq:LQ} with respect to the lapse function $N$. Since $\{p_N,\mathcal C_{AB}\}=0$, the primary constraint $p_N\approx0$ and the secondary constraint $\mathcal C_{AB}\approx0$ are first-class constraints. Moreover, $\dot{\mathcal C}_{AB}=\{\mathcal C_{AB},H_T\}=0$, so no additional constraints arise. In the subsequent canonical analysis, we shall examine the dynamics of the model in the six-dimensional phase space of canonical variables $(N,A,B;p_N,p_A,p_B)$.

Denoting the left-hand sides of the Euler--Lagrange equations \eqref{eq:constraintvel}, \eqref{eq:eomA}, and \eqref{eq:eomB} by $\mathcal E_N$, $\mathcal E_A$, and $\mathcal E_B$, respectively, and substituting the metric functions \eqref{eq:mf}, we obtain
\begin{align}
\mathcal E_N
&=\frac{\sqrt{F(r)}}{2}
\left[
rF'(r)+F(r)+1-\frac{Q^2}{r^2}
\right]=0,
\label{eq:RNcheckN}\\*
\mathcal E_A
&=\frac{1}{2F(r)}
\left[
rF'(r)+F(r)+1-\frac{Q^2}{r^2}
\right]=0,
\label{eq:RNcheckA}\\*
\mathcal E_B
&=\frac{1}{\sqrt{F(r)}}
\left[
\frac{r}{2}F''(r)+F'(r)
+\frac{Q^2}{r^3}
\right]=0.
\label{eq:RNcheckB}
\end{align}

The Reissner--Nordström solution has zero scalar curvature, which is consistent with the fact that the trace of the electromagnetic energy--momentum tensor is zero. Indeed, substituting the metric functions \eqref{eq:mf} into the expression for ${}^{(4)}R$ from \eqref{eq:scalarcurvature}, and using the relation $F(r)=-f(r)$ together with the explicit form of $f(r)$ from \eqref{eq:rnhorizons}, we obtain
\begin{equation}
{}^{(4)}R
=F''(r)+\frac{4}{r}F'(r)
+\frac{2}{r^2}\bigl(F(r)+1\bigr)=0.
\end{equation}
On the other hand, the electromagnetic energy--momentum tensor takes the form
\begin{equation}
T_{\mu\nu}=\frac{1}{4\pi}
\left(
F_{\mu\alpha}F_\nu{}^\alpha
-\frac14 g_{\mu\nu}
F_{\alpha\beta}F^{\alpha\beta}
\right),
\end{equation}
so its trace is
\begin{equation}
T=g^{\mu\nu}T_{\mu\nu}
=\frac{1}{4\pi}
\left(
F_{\alpha\beta}F^{\alpha\beta}
-\frac44 F_{\alpha\beta}F^{\alpha\beta}
\right)=0.
\label{eq:tragEM}
\end{equation}
Contracting the Einstein field equations gives ${}^{(4)}R=-8\pi T=0$. However, vanishing scalar curvature does not imply that spacetime is flat. The necessary and sufficient condition for flatness is the vanishing of the Riemann tensor $R^\rho{}_{\sigma\mu\nu}=0$, which is not satisfied by the Reissner--Nordström solution. For example, the component
$R^\theta{}_{\varphi\theta\varphi}
=(2M/r-Q^2/r^2)\sin^2\theta$
is nonzero.

\section{Canonical Elimination of Charge from the Hamiltonian Constraint}
\subsection{Kinetic Minisuperspace}

We start from the Lagrangian \eqref{eq:LQ}, whose kinetic part has the form
\begin{equation}
L_{\mathrm{kin}}=-\frac{\ell}{N}\left(B\dot A\dot B+\frac{A}{2}\dot B^2\right).
\label{eq:Lkin}
\end{equation}
This expression can be written as
\begin{equation}
L_{\mathrm{kin}}=
\frac{\ell}{2N}G_{ij}(q)\dot q^i\dot q^j,
\end{equation}
where $q^i=(A,B)$ are the generalized coordinates of the two-dimensional kinetic minisuperspace, and $G_{ij}$ is its metric tensor. Comparing the previous expressions, we obtain
\begin{equation}
G_{ij}=\begin{pmatrix}
0 & -B\\
-B & -A
\end{pmatrix}.
\end{equation}
Thus, the squared line element of this minisuperspace is
\begin{equation}
ds_{\mathrm{mini}}^2
=G_{ij}d q^id q^j
=-2B\,d Ad B-A(d B)^2,
\qquad
\det G=-B^2<0.
\label{eq:supermetric}
\end{equation}
Since the determinant of the metric tensor $G_{ij}$ is negative, its eigenvalues have opposite signs, and the kinetic minisuperspace therefore has a Lorentzian signature. To examine its curvature, we introduce the generalized coordinates
\begin{equation}
U=A\sqrt B,\qquad
V=\frac{2}{3}B^{3/2}.
\label{eq:UV}
\end{equation}
Their differentials are
\begin{equation}
d U=\sqrt B\,d A+
\frac{A}{2\sqrt B}\,d B,
\qquad
d V=\sqrt B\,d B.
\end{equation}
Substituting these expressions into \eqref{eq:supermetric}, we obtain
\begin{equation}
ds_{\mathrm{mini}}^2
=-2\left(
\sqrt B\,d A+
\frac{A}{2\sqrt B}\,d B
\right)\sqrt B\,d B
=-2\,d Ud V.
\label{eq:miniUV}
\end{equation}

For $z=t$, we have $[A]=1$ and $[B]=\mathsf{L}$, so \eqref{eq:UV} gives $[U]=\mathsf{L}^{1/2}$ and $[V]=\mathsf{L}^{3/2}$. Choosing an arbitrary fixed reference length $\ell_*>0$, we introduce the coordinates
\begin{equation}
T=\frac{\ell_* U+V}{\sqrt{2\ell_*}},\qquad
X=\frac{\ell_* U-V}{\sqrt{2\ell_*}}.
\label{eq:TX}
\end{equation}
The coordinates $T$ and $X$ have the dimension of length. Expressing $U$ and $V$ in terms of $T$ and $X$ using
\eqref{eq:TX} and substituting their differentials into \eqref{eq:miniUV}, we obtain
\begin{equation}
ds_{\mathrm{mini}}^2=-d T^2+d X^2.
\label{eq:miniMinkowski}
\end{equation}
Under the replacement $\ell_*\to\alpha\ell_*$, where $\alpha>0$ is an arbitrary dimensionless constant, the line element \eqref{eq:miniMinkowski} remains unchanged. Since $B=(3V/2)^{2/3}$ and $A=U/\sqrt B$, the region $A>0$, $B>0$ maps bijectively onto $U>0$, $V>0$, or equivalently $T>|X|$. The kinetic minisuperspace is therefore isometric to the interior of the future light cone of two-dimensional Minkowski space with signature $(-+)$.

In these coordinates, the kinetic term \eqref{eq:Lkin} of the Lagrangian \eqref{eq:LQ} becomes
\begin{equation}
L_{\mathrm{kin}}
=-\frac{\ell}{N}\dot U\dot V
=\frac{\ell}{2N}
\left(-\dot T^2+\dot X^2\right).
\label{eq:miniKinetic}
\end{equation}
The quadratic form in parentheses has constant coefficients of opposite signs. To determine whether the full Lagrangian is quadratic, we also examine its potential term
\begin{equation}
L_{\mathrm{pot}}
=\frac{\ell NA}{2}
\left(1-\frac{Q^2}{B^2}\right).
\end{equation}
In the coordinates $(U,V)$, it becomes
\begin{equation}
L_{\mathrm{pot}}
=\frac{\ell N U}{2\sqrt{B(V)}}
\left(1-\frac{Q^2}{B(V)^2}\right),
\qquad
B(V)=\left(\frac{3V}{2}\right)^{2/3}.
\end{equation}
Substituting for $U$ and $V$ using \eqref{eq:TX}, we obtain
\begin{equation}
L_{\mathrm{pot}}
=\frac{\ell N(T+X)}{2\sqrt{2\ell_*}}
\left(\frac{3\sqrt{\ell_*}(T-X)}{2\sqrt{2}}\right)^{-1/3}
\left[
1-Q^2
\left(\frac{3\sqrt{\ell_*}(T-X)}{2\sqrt{2}}\right)^{-4/3}
\right].
\end{equation}
We see that this term is not a quadratic function of the new variables. Therefore, the flatness of the kinetic minisuperspace does not, by itself, ensure that the full Lagrangian \eqref{eq:LQ} has a quadratic form. For this reason, we shall examine whether suitable canonical transformations and a redefinition of the lapse function can yield a Lagrangian that is quadratic in the new configuration variables and their corresponding generalized velocities.

Similar geometric properties of the Reissner--Nordström minisuperspace have also been investigated in earlier literature, including an Einstein--Maxwell formulation with an electromagnetic variable \cite{Christodoulakis}.

For the subsequent canonical analysis, it is more convenient to introduce new configuration variables and a corresponding parametrization of the lapse function in the form
\begin{equation}
\xi=\frac{A^2B}{2}>0,\qquad
b=B>0,\qquad
n=NA>0.
\label{eq:xi}
\end{equation}
Since $\dot\xi=AB\dot A+(A^2/2)\dot B$,
the Lagrangian \eqref{eq:LQ} takes the simpler form
\begin{equation}
L_Q=\ell\left[
-\frac{\dot\xi\dot b}{n}
+\frac n2\left(1-\frac{Q^2}{b^2}\right)
\right].
\label{eq:Lxib}
\end{equation}
The generalized momenta conjugate to the functions $n$, $\xi$, and $b$ are, respectively,
\begin{equation}
p_n=\frac{\partial L_Q}{\partial\dot{n}}=0,\qquad
p_\xi=\frac{\partial L_Q}{\partial\dot{\xi}}
=-\ell\frac{\dot b}{n},\qquad
p_b=\frac{\partial L_Q}{\partial\dot{b}}
=-\ell\frac{\dot\xi}{n}.
\label{eq:M1}
\end{equation}
In the new canonical variables, the primary Dirac constraint takes the form $p_n\approx0$.

The point transformation of the configuration variables \eqref{eq:xi} is accompanied by the corresponding transformation of the generalized momenta in the form
\begin{equation}
p_N=Ap_n,\qquad
p_A=ABp_\xi+Np_n,\qquad
p_B=\frac{A^2}{2}p_\xi+p_b.
\label{eq:pxi}
\end{equation}
Let us now verify that the transformation defined by \eqref{eq:xi} and \eqref{eq:pxi} is canonical. First, from \eqref{eq:xi} we find
\begin{equation}
\begin{gathered}
d\xi=AB\,dA+\frac{A^2}{2}\,dB,\\
db=dB,\qquad dn=A\,dN+N\,dA.
\end{gathered}
\end{equation}
Using the previously derived relations, we have
\begin{equation}
p_N\,dN+p_A\,dA+p_B\,dB
=p_n\,dn+p_\xi\,d\xi+p_b\,db,
\end{equation}
which shows that the canonical differential one-form is exactly preserved. Therefore, the change of configuration variables \eqref{eq:xi}, together with the momentum transformation \eqref{eq:pxi}, constitutes a canonical transformation in the phase space defined by the canonical variables $(N,A,B;p_N,p_A,p_B)$.

The canonical Hamiltonian and the Hamiltonian constraint in the new canonical variables are then, respectively,
\begin{equation}
H=p_n\dot n+p_\xi\dot\xi+p_b\dot b-L_Q=n\mathcal C_Q,\qquad
\mathcal C_Q=-\frac{p_\xi p_b}{\ell}
-\frac{\ell}{2}+\frac{\ell Q^2}{2b^2}\approx0.
\label{eq:Cxib}
\end{equation}
The total Hamiltonian in the new canonical variables then takes the form
\begin{equation}
H_T=H+\lambda_np_n=n\mathcal C_Q+\lambda_np_n,
\label{eq:HTxib}
\end{equation}
where $\lambda_n=\lambda_n(\tau)$ is an arbitrary Lagrange multiplier\footnote{\label{fn:pn}Using the transformation relations \eqref{eq:xi} and \eqref{eq:pxi}, it can be shown that the canonical Hamiltonian \eqref{eq:hamiltonian}, expressed in the new canonical variables $(n,\xi,b;p_n,p_\xi,p_b)$, differs from the canonical Hamiltonian in \eqref{eq:Cxib} by a term proportional to $p_n$. In the total Hamiltonian, this difference can be compensated for by an appropriate redefinition of the Lagrange multiplier.}. The constraints $p_n\approx0$ and $\mathcal C_Q\approx0$ are first-class constraints, since $\{p_n,\mathcal C_Q\}=0$. Notice that $\xi$ is a cyclic variable, since the Lagrangian \eqref{eq:Lxib} does not depend explicitly on it, and hence its conjugate momentum $p_\xi$ is constant.

\subsection{Generating Function of the Canonical Transformation and the \texorpdfstring{$Q$}{Q}-Independent Form of the Hamiltonian Constraint and the Lagrangian}

To remove the explicit dependence of the Hamiltonian constraint in the form \eqref{eq:Cxib} on the charge $Q$, we consider a canonical transformation from the variables
$(n,\xi,b;p_n,p_\xi,p_b)$ to the variables
$(n_{\rm new},\Xi,b_{\rm new};P_n,P_\Xi,P_b)$.
To construct this transformation, we use a type-2 generating function, which depends on the old generalized coordinates and the new generalized momenta
\begin{equation}
\mathcal F_2(n,\xi,b;P_n,P_\Xi,P_b)
=nP_n+\xi P_\Xi+bP_b
-\frac{\ell^2Q^2}{2P_\Xi b},\qquad P_\Xi\ne0.
\label{eq:F2}
\end{equation}
This generating function\footnote{For a vanishing cosmological constant and at fixed charge, the generating function of the canonical transformation used by Sano and Yokokura~\cite{SanoYokokura} can be written in a form similar to that in \eqref{eq:F2}. After matching the variables and normalization conventions, the generating function in Ref.~\cite{SanoYokokura} contains two terms proportional to $Q^2$, one of which, $-\ell^2Q^2/(2P_\Xi b)$, also appears in \eqref{eq:F2}, while the other is proportional to $Q^2b/P_\Xi$.} defines the canonical transformation through the partial derivatives
\begin{equation}
\begin{alignedat}{3}
p_n&=\frac{\partial\mathcal F_2}{\partial n}=P_n,
&\qquad p_\xi&=\frac{\partial\mathcal F_2}{\partial\xi}=P_\Xi,
&\qquad p_b&=\frac{\partial\mathcal F_2}{\partial b}
=P_b+\frac{\ell^2Q^2}{2P_\Xi b^2},\\[6pt]
n_{\rm new}&=\frac{\partial\mathcal F_2}{\partial P_n}=n,
&\qquad \Xi&=\frac{\partial\mathcal F_2}{\partial P_\Xi}
=\xi+\frac{\ell^2Q^2}{2P_\Xi^2b},
&\qquad b_{\rm new}&=\frac{\partial\mathcal F_2}{\partial P_b}=b.
\end{alignedat}
\label{eq:cantrans}
\end{equation}
The canonical nature of the transformation follows from the values of the fundamental Poisson brackets
\begin{equation}
\begin{aligned}
\{n_{\rm new},P_n\}
&=\{\Xi,P_\Xi\}=\{b_{\rm new},P_b\}=1,\\
\{\Xi,b_{\rm new}\}
&=\{\Xi,P_b\}=\{b_{\rm new},P_\Xi\}
=\{P_\Xi,P_b\}=0,\\
\{n_{\rm new},\Xi\}
&=\{n_{\rm new},b_{\rm new}\}
=\{n_{\rm new},P_\Xi\}
=\{n_{\rm new},P_b\}=0,\\
\{P_n,\Xi\}
&=\{P_n,b_{\rm new}\}
=\{P_n,P_\Xi\}=\{P_n,P_b\}=0.
\end{aligned}
\end{equation}

Substituting \eqref{eq:cantrans} into the Hamiltonian constraint in \eqref{eq:Cxib}, we obtain
\begin{equation}
\mathcal C_Q
=-\frac{P_\Xi}{\ell}
\left(
P_b+\frac{\ell^2Q^2}{2P_\Xi b^2}
\right)
-\frac{\ell}{2}
+\frac{\ell Q^2}{2b^2}
=-\frac{P_\Xi P_b}{\ell}
-\frac{\ell}{2}.
\end{equation}
Thus, the terms containing the charge $Q$ cancel, and from \eqref{eq:Cxib}, \eqref{eq:HTxib}, and \eqref{eq:cantrans} we obtain the canonical Hamiltonian, the Hamiltonian constraint, and the total Hamiltonian in the new variables
\begin{equation}
H=n\mathcal C_0,\qquad
\mathcal C_0=-\frac{P_\Xi P_b}{\ell}
-\frac{\ell}{2}\approx0,\qquad
H_T=n\mathcal C_0+\lambda_n P_n.
\label{eq:Cfree}
\end{equation}
Relations \eqref{eq:cantrans} define an exact canonical transformation, which, for $Q\ne0$, is not an ordinary point transformation since the new coordinate $\Xi$ also depends on the momentum $P_\Xi$.

To determine the corresponding boundary contribution to the Hamiltonian action, let us consider the difference between the canonical differential one-forms in the old variables $(n,\xi,b;p_n,p_\xi,p_b)$ and the new variables $(n_{\rm new},\Xi,b_{\rm new};P_n,P_\Xi,P_b)$. For a type-2 generating function $\mathcal F_2$, we have
\begin{equation}
p_i\,d q^i-\widetilde p_i\,d\widetilde q^{\,i}
=d\left(\mathcal F_2-\widetilde p_i
\widetilde q^{\,i}\right).
\end{equation}
In our case, using \eqref{eq:F2} and \eqref{eq:cantrans}, we obtain
\begin{equation}
\mathcal F_2-P_nn_{\mathrm{new}}
-P_\Xi\Xi-P_bb_{\mathrm{new}}
=-\frac{\ell^2Q^2}{P_\Xi b},
\end{equation}
so that
\begin{equation}
p_n\,dn+p_\xi\,d\xi+p_b\,db
-P_n\,dn_{\mathrm{new}}-P_\Xi\,d\Xi
-P_b\,db_{\mathrm{new}}
=d\left(-\frac{\ell^2Q^2}{P_\Xi b}\right).
\label{eq:boundarycanonical}
\end{equation}
Therefore, for the canonical transformation \eqref{eq:cantrans}, the difference between the canonical differential one-forms is an exact differential\footnote{This difference does not affect the canonical nature of the transformation, since the exterior derivative of the difference between the canonical one-forms is zero, and the symplectic two-form is therefore preserved.}. To determine the consequences of this relation for the Hamiltonian action $S_Q$ corresponding to the Lagrangian $L_Q$ in \eqref{eq:Lxib}, we start from its general form in the original canonical variables
\begin{equation}
\begin{aligned}
S_Q
&=\int_{\tau_1}^{\tau_2}
\left(
p_n\dot n+p_\xi\dot\xi+p_b\dot b-H_T
\right)d\tau\\[6pt]
&=\int_{\tau_1}^{\tau_2}
\left(
p_n\dot n+p_\xi\dot\xi+p_b\dot b
-n\mathcal C_Q-\lambda_np_n
\right)d\tau,
\end{aligned}
\label{eq:SQ}
\end{equation}
where $\mathcal C_Q$ and $H_T$ are given by \eqref{eq:Cxib} and \eqref{eq:HTxib}, respectively. Under the canonical transformation \eqref{eq:cantrans}, $\mathcal C_Q$ is transformed into $\mathcal C_0$ from \eqref{eq:Cfree}, while, according to \eqref{eq:boundarycanonical}, the canonical part of the integrand in \eqref{eq:SQ} is transformed as follows:
\begin{equation}
p_n\dot n+p_\xi\dot\xi+p_b\dot b
=P_n\dot n_{\mathrm{new}}+P_\Xi\dot\Xi
+P_b\dot b_{\mathrm{new}}+\frac{d}{d\tau}
\left(-\frac{\ell^2Q^2}{P_\Xi b}\right).
\end{equation}
Since $n_{\mathrm{new}}=n$ and $b_{\mathrm{new}}=b$ according to \eqref{eq:cantrans}, we retain the notation $n$ and $b$ for the new configuration variables in what follows. Substituting the previous expression into \eqref{eq:SQ}, we obtain the Hamiltonian action in the new canonical variables
\begin{equation}
S_Q=S_0+
\left[
-\frac{\ell^2Q^2}{P_\Xi b}
\right]_{\tau_1}^{\tau_2},
\label{eq:GT}
\end{equation}
where
\begin{equation}
S_0=\int_{\tau_1}^{\tau_2}
\left(
P_n\dot n+P_\Xi\dot\Xi+P_b\dot b
-n\mathcal C_0-\lambda_nP_n
\right)d\tau
\label{eq:S0}
\end{equation}
is the part of the action $S_Q$ excluding the isolated boundary term\footnote{Relation \eqref{eq:GT} holds for any curve in phase space within the domain of the canonical transformation under consideration.}.

Let us now determine the Lagrangian corresponding to the Hamiltonian action $S_0$ in \eqref{eq:S0}, expressed in terms of the configuration variables $n$, $\Xi$, and $b$ and generalized velocities. Since the total Hamiltonian is given by $H_T=n\mathcal C_0+\lambda_nP_n$ according to \eqref{eq:Cfree}, Hamilton's equations for the new generalized coordinates are
\begin{equation}
\dot n
=\frac{\partial H_T}{\partial P_n}
=\lambda_n,\qquad
\dot\Xi
=\frac{\partial H_T}{\partial P_\Xi}
=-\frac{nP_b}{\ell},\qquad
\dot b
=\frac{\partial H_T}{\partial P_b}
=-\frac{nP_\Xi}{\ell}.
\end{equation}
From the previous equations and the variation of the action \eqref{eq:S0} with respect to the Lagrange multiplier $\lambda_n$, we obtain
\begin{equation}
P_n=0,\qquad
P_\Xi=-\ell\frac{\dot b}{n},
\qquad
P_b=-\ell\frac{\dot\Xi}{n}.
\end{equation}
The primary Dirac constraint is now $P_n\approx0$, which also follows directly from the transformation relations \eqref{eq:cantrans}. Finally, substituting the previous relations into the integrand of expression \eqref{eq:S0}, we obtain the Lagrangian $L_0$ corresponding to the Hamiltonian action $S_0$
\begin{equation}
\begin{aligned}
L_0
&=P_n\dot n+P_\Xi\dot\Xi+P_b\dot b-H_T
=P_\Xi\dot\Xi+P_b\dot b
+\frac{nP_\Xi P_b}{\ell}+\frac{n\ell}{2}\\
&=-\frac{2\ell\dot\Xi\dot b}{n}
+\frac{\ell\dot\Xi\dot b}{n}+\frac{n\ell}{2}
=\ell\left(-\frac{\dot\Xi\dot b}{n}+\frac n2\right).
\end{aligned}
\label{eq:L0}
\end{equation}

The canonical transformation \eqref{eq:cantrans} preserves the form of Hamilton's equations of motion, thus ensuring the equivalence of the local Hamiltonian dynamics in the old and new canonical variables. Since, according to \eqref{eq:GT}, the actions $S_Q$ and $S_0$ differ only by a boundary term, which does not affect the local equations of motion, the action $S_0$ and its corresponding Lagrangian $L_0$ can be used to derive the oscillator representation. However, when considering the equivalence of the variational problem defined by the action $S_Q$ in the old canonical variables and the problem defined by the action $S_0$ in the new canonical variables, it is necessary to take into account the boundary term in \eqref{eq:GT} and the compatibility of the corresponding boundary conditions, namely the conditions on the variations of the old and new canonical variables at the endpoints of the interval\footnote{If $\delta\xi=\delta b=0$ at the endpoints of the interval $[\tau_1,\tau_2]$, then, according to \eqref{eq:cantrans}, with $Q$ and $\ell$ fixed, we obtain $\delta\Xi=-\frac{\ell^2Q^2}{P_\Xi^3 b}\,\delta P_\Xi$, so that in general $\delta\Xi\ne0$. However, when the boundary term in \eqref{eq:GT} is retained, the relation $P_\Xi\delta\Xi+P_b\delta b+\delta\left(-\frac{\ell^2Q^2}{P_\Xi b}\right)=0$ holds at the endpoints of the interval. The contribution of the lapse function to the boundary variation is the same in both descriptions, $P_n\delta n=p_n\delta n$, and vanishes on the primary constraint hypersurface.}. In the case $Q=0$, the generating function \eqref{eq:F2} reduces to $\mathcal F_2=nP_n+\xi P_\Xi+bP_b$, and the canonical transformation \eqref{eq:cantrans} becomes the identity transformation. We then have $p_n=P_n$, $p_\xi=P_\Xi$, $p_b=P_b$, $n_{\mathrm{new}}=n$, $\Xi=\xi$, and $b_{\mathrm{new}}=b$, while the boundary term in \eqref{eq:GT}
vanishes, so that $S_Q=S_0$.

Sano and Yokokura \cite{SanoYokokura} considered a spherically symmetric Einstein--Maxwell model with a cosmological constant. With an appropriate choice of the lapse function and a canonical transformation, they showed that the Hamiltonian of this model can be reduced to the form of a free-particle Hamiltonian in a three-dimensional minisuperspace, up to an additive constant. On this basis, they constructed the Schrödinger symmetry algebra of the system under consideration. In this paper, we consider the spherically symmetric Kantowski--Sachs model of the Reissner--Nordström T-region with a vanishing cosmological constant and fixed charge $Q$, with the electromagnetic variable $\Phi$ already eliminated, and construct the corresponding canonical transformation as a starting point for investigating the oscillator structure of the model. We also note that the function $\mathcal C_0$ in \eqref{eq:Cfree} has the form of the Hamiltonian of a free particle in a two-dimensional minisuperspace, up to an additive constant.

\section{Oscillator Representation}

To derive the oscillator representation, we start from the Lagrangian $L_0$ in \eqref{eq:L0}, with the Hamiltonian constraint \eqref{eq:Cfree}. Taking into account that $\Xi>0$ follows from \eqref{eq:xi} and \eqref{eq:cantrans}, we introduce the new configuration variables $x$ and $y$ as follows:
\begin{equation}
\alpha=\sqrt{\frac{2\Xi}{b}}>0,\qquad
b=\frac12(x-y)^2>0,\qquad
\alpha=\frac{x+y}{x-y},\qquad x-y>0.
\label{eq:oscchange}
\end{equation}
From the previous relations, it follows that $x=\sqrt{b/2}(\alpha+1)$ and $y=\sqrt{b/2}(\alpha-1)$, so that
\begin{equation}
\Xi=\frac{(x+y)^2}{4},\qquad
b=\frac{(x-y)^2}{2}.
\label{eq:xibxy}
\end{equation}
We redefine the lapse function as
\begin{equation}
n=(x^2-y^2)\Lap=2b\alpha\Lap.
\label{eq:lapseosc}
\end{equation}
Since $x^2-y^2=2b\alpha>0$ in the chosen domain, the redefinition is regular, and from \eqref{eq:xi} it also follows that $\Lap>0$.

Since, according to \eqref{eq:xibxy},
\begin{equation}
\dot\Xi\dot b
=\frac{x^2-y^2}{2}
(\dot x^2-\dot y^2),
\end{equation}
substitution into the Lagrangian \eqref{eq:L0}, together with the use of \eqref{eq:lapseosc}, yields the Lagrangian of the OGO system
\begin{equation}
L_{\mathrm{OGO}}
=-\frac{\ell}{2\Lap}
(\dot x^2-\dot y^2)
+\frac{\ell\Lap}{2}(x^2-y^2).
\label{eq:LOGO}
\end{equation}

The corresponding generalized momenta are
\begin{equation}
p_{\Lap}=\frac{\partial L_{\mathrm{OGO}}}{\partial\dot{\Lap}}=0,\qquad
p_x=\frac{\partial L_{\mathrm{OGO}}}{\partial\dot{x}}=-\frac{\ell\dot x}{\Lap},\qquad
p_y=\frac{\partial L_{\mathrm{OGO}}}{\partial\dot{y}}=\frac{\ell\dot y}{\Lap}.
\label{eq:impulsi}
\end{equation}
The primary Dirac constraint in this canonical representation reads $p_{\Lap}\approx0$. The canonical Hamiltonian, the Hamiltonian constraint, and the total Hamiltonian in the new canonical variables $(\Lap,x,y;p_{\Lap},p_x,p_y)$ take, respectively, the form
\begin{equation}
\begin{aligned}
H&=p_{\Lap}\dot{\Lap}+p_x\dot{x}+p_y\dot{y}-L_{\mathrm{OGO}}
=\Lap\mathcal C_{\mathrm{OGO}},\\
\mathcal C_{\mathrm{OGO}}
&=-\frac{p_x^2+\ell^2x^2}{2\ell}
+\frac{p_y^2+\ell^2y^2}{2\ell}
\approx0,\\
H_T&=H+\lambda_{\Lap}p_{\Lap}
=\Lap\mathcal C_{\mathrm{OGO}}+\lambda_{\Lap}p_{\Lap},
\end{aligned}
\label{eq:COGO}
\end{equation}
where $\lambda_{\Lap}=\lambda_{\Lap}(\tau)$ is an arbitrary Lagrange multiplier. Requiring the primary constraint to be preserved, $\dot{p}_{\Lap}=-\mathcal C_{\mathrm{OGO}}\approx0$, yields the secondary constraint $\mathcal C_{\mathrm{OGO}}\approx0$. Both constraints are first-class constraints, since $\{p_{\Lap},\mathcal C_{\mathrm{OGO}}\}=0$.

The point transformation of the configuration variables \eqref{eq:xibxy} and the redefinition of the lapse function \eqref{eq:lapseosc} are accompanied by the transformation of the generalized momenta in the form
\begin{equation}
\begin{aligned}
p_{\Lap}&=(x^2-y^2)P_n,\\
p_x&=\frac{x+y}{2}P_\Xi+(x-y)P_b+2x\Lap P_n,\\
p_y&=\frac{x+y}{2}P_\Xi-(x-y)P_b-2y\Lap P_n.
\end{aligned}
\label{eq:oscpxpy}
\end{equation}
From these relations, we obtain
\begin{equation}
2(x^2-y^2)P_\Xi P_b
=\left(p_x-\frac{2x\Lap p_{\Lap}}{x^2-y^2}\right)^2
-\left(p_y+\frac{2y\Lap p_{\Lap}}{x^2-y^2}\right)^2,
\label{eq:oscproductexact}
\end{equation}
which, together with \eqref{eq:Cfree}, allows us to express the function $\mathcal C_0$ in terms of the new canonical variables $(\Lap,x,y;p_{\Lap},p_x,p_y)$ and write
\begin{equation}
\mathcal C_0
=-\frac{
\left(p_x-\frac{2x\Lap p_{\Lap}}{x^2-y^2}\right)^2
-\left(p_y+\frac{2y\Lap p_{\Lap}}{x^2-y^2}\right)^2
}{2\ell(x^2-y^2)}-\frac{\ell}{2}\approx0.
\label{eq:C0osc}
\end{equation}
In particular, on the primary constraint hypersurface $p_{\Lap}\approx0$, the equality in the previous relation reduces to
\begin{equation}
\mathcal C_0\approx
-\frac{p_x^2-p_y^2}{2\ell(x^2-y^2)}
-\frac{\ell}{2},
\label{eq:C0oscweak}
\end{equation}
from which, by comparison with the corresponding expression in \eqref{eq:COGO}, we obtain
\begin{equation}
\mathcal C_{\mathrm{OGO}}\approx(x^2-y^2)\mathcal C_0.
\label{eq:constraintrelation}
\end{equation}
Since $x^2-y^2>0$ in the chosen domain, it follows from the previous equation that, together with the constraint $p_{\Lap}\approx0$, the Hamiltonian constraints \eqref{eq:COGO} and \eqref{eq:C0osc} define the same constraint surface in phase space\footnote{A remark analogous to that in footnote~\ref{fn:pn} applies here. Namely, using the transformation relations \eqref{eq:xibxy}, \eqref{eq:lapseosc}, and \eqref{eq:oscpxpy}, it can be shown that the canonical Hamiltonian in \eqref{eq:Cfree}, expressed in the new canonical variables $(\Lap,x,y;p_{\Lap},p_x,p_y)$, differs from the canonical Hamiltonian in \eqref{eq:COGO} by a term proportional to $p_{\Lap}$. In the total Hamiltonian, this difference can be compensated for by an appropriate redefinition of the Lagrange multiplier.}.

Notice that the equations \eqref{eq:xibxy} and \eqref{eq:lapseosc} constitute a point transformation. The relations \eqref{eq:oscpxpy} ensure the preservation of the canonical differential one-form
\begin{equation}
P_n\,dn+P_\Xi\,d\Xi+P_b\,db
=p_{\Lap}\,d\Lap+p_x\,dx+p_y\,dy,
\end{equation}
which implies that the transformation \eqref{eq:xibxy}, together with the lapse function rescaling \eqref{eq:lapseosc} and the corresponding momentum transformations \eqref{eq:oscpxpy}, is canonical. However, the complete transformation from the initial variables $(N,A,B;p_N,p_A,p_B)$ to $(\Lap,x,y;p_{\Lap},p_x,p_y)$, although canonical, is not a point transformation for $Q\ne0$, since the coordinate $\Xi$, according to \eqref{eq:cantrans}, also depends on the momentum $P_\Xi$.

From the Lagrangian \eqref{eq:LOGO}, we obtain the Euler--Lagrange equations of motion in the new coordinates
\begin{equation}
\frac{d}{d\tau}\left(\frac{\dot{x}}{\widetilde{N}}\right)+\widetilde{N}x=0,\qquad
\frac{d}{d\tau}\left(\frac{\dot{y}}{\widetilde{N}}\right)+\widetilde{N}y=0,
\label{eq:kjk1}
\end{equation}
which, with the gauge choice $\Lap=1$ for the lapse function, become
\begin{equation}
\ddot x+x=0,\qquad
\ddot y+y=0.
\label{eq:kjk2}
\end{equation}
Thus, we have a system of two uncoupled linear harmonic oscillators of equal frequencies $\omega=1$. Comparing  \eqref{eq:COGO} with the standard Hamiltonian of a linear harmonic oscillator {\thickmuskip=5mu minus 4mu \medmuskip=4mu minus 3mu $H_{\mathrm{osc}}=\nobreak p^2/(2m)+\nobreak m\omega^2q^2/2$}, we identify the corresponding expressions for the oscillator energies
\begin{equation}
E_x=\frac{p_x^2+\ell^2x^2}{2\ell},
\qquad
E_y=\frac{p_y^2+\ell^2y^2}{2\ell}.
\label{eq:oscillator}
\end{equation}
These energies are integrals of motion, and from the Hamiltonian constraint in \eqref{eq:COGO}, which can also be written in the form $\mathcal C_{\mathrm{OGO}}=-E_x+E_y \approx0$, it follows that $E_x=E_y$. The value $\omega=1$ refers to the chosen parametrization with $\Lap=1$ and does not represent a coordinate-independent physical characteristic of the Reissner--Nordström black hole. In general, this choice of the lapse function implies a reparametrization of the evolution relative to the initial choice $\tau=r$.

The equations of motion \eqref{eq:kjk1} can also be obtained from Hamilton's equations for the system with the total Hamiltonian given in \eqref{eq:COGO}, without imposing the Dirac constraints. With this in mind, the obtained oscillator representation, at the level of the equations of motion, is valid throughout the chosen domain of the six-dimensional phase space of the OGO system. However, physically allowed solutions that describe the original model in this canonical representation must satisfy both the primary constraint $p_{\Lap}\approx0$ and the Hamiltonian constraint $\mathcal C_{\mathrm{OGO}}\approx0$.

Although the Hamiltonian constraint in \eqref{eq:COGO} does not explicitly contain the charge $Q$, as we shall see in the next section, it remains present in the reconstruction of the original geometric variables and in the determination of the physically allowed region of the phase space of the oscillator model. In particular, when $Q\to0$, we have $\Xi\to\xi$ and $\alpha\to A$. The Lagrangian \eqref{eq:LOGO}, obtained by the transformation \eqref{eq:oscchange} and the redefinition of the lapse function \eqref{eq:lapseosc}, then describes the dynamics of the Schwarzschild black hole interior in the two-oscillator representation.

\section{Reconstruction of the Metric Functions and Conditions of Validity}

\subsection{Expressing the Metric Functions in Terms of the Canonical Variables of the OGO System}

Although the function $\Phi(\tau)$ has been eliminated by the Routh transformation \eqref{eq:routh}, and the explicit dependence of the Hamiltonian constraint $\mathcal C_Q$ in \eqref{eq:Cxib} on the charge $Q$ has been removed by the canonical transformation \eqref{eq:cantrans}, the charge $Q$ appears in the reconstruction of the original metric functions in terms of the canonical variables of the OGO system $(\Lap,x,y;p_{\Lap},p_x,p_y)$.

Indeed, on the primary constraint hypersurface $p_{\Lap}\approx0$, from \eqref{eq:xi}, \eqref{eq:cantrans}, \eqref{eq:oscchange}, and \eqref{eq:oscpxpy}, it follows that
\begin{equation}
\begin{aligned}
B&=b=\frac12(x-y)^2,\\[4pt]
A^2&=\frac{(x+y)^2}{(x-y)^2}
\left[
1-\frac{4\ell^2Q^2}
{(p_x+p_y)^2(x-y)^2}
\right],\\[4pt]
P_\Xi&=\frac{p_x+p_y}{x+y}.
\end{aligned}
\label{eq:recover}
\end{equation}
The original lapse function $N$ is related to the oscillator variables $x$ and $y$ and the new lapse function $\Lap$ through the previously introduced redefinitions \eqref{eq:xi} and \eqref{eq:lapseosc}, from which we obtain
\begin{equation}
N=\frac{(x^2-y^2)\Lap}{A}.
\label{eq:LC}
\end{equation}

Taking into account \eqref{eq:F2}, \eqref{eq:oscchange}, and \eqref{eq:recover}, as well as the initial assumption of positive metric functions, we find that the canonical variables of the OGO system must satisfy the conditions
\begin{equation}
x>|y|,\qquad p_x+p_y\ne0,\qquad
(p_x+p_y)^2(x-y)^2>4\ell^2Q^2.
\label{eq:physicaldomain}
\end{equation}
These conditions determine the region of the phase space of the OGO system on the primary constraint hypersurface $p_{\Lap}\approx0$ in which a regular reconstruction of the original metric functions $N$, $A$, and $B$ is possible by means of the previously derived relations \eqref{eq:recover} and \eqref{eq:LC}. In addition to these conditions, as emphasized in the previous section, the solutions of the equations of motion of the OGO system \eqref{eq:kjk1} must also satisfy the Hamiltonian constraint in \eqref{eq:COGO} in order to correspond to physically allowed solutions of the model under consideration.

\subsection{Reissner--Nordström Solution in Oscillator Variables}

In view of the above, throughout this section we shall assume that the primary constraint $p_{\Lap}\approx0$ is satisfied. For the metric functions of the Reissner--Nordström geometry in \eqref{eq:mf}, in the initial parametrization $\tau=r$, according to \eqref{eq:xi}, we have $b(\tau)=B(\tau)=\tau$, $\dot b=1$, and $n(\tau)=N(\tau)A(\tau)=1$. From \eqref{eq:rnhorizons}, \eqref{eq:M1}, and \eqref{eq:cantrans}, we obtain
\begin{equation}
\xi=M-\frac b2-\frac{Q^2}{2b},\qquad
p_\xi=-\ell,\qquad
\Xi=M-\frac b2,\qquad
P_\Xi=-\ell,
\label{eq:RNdata}
\end{equation}
while from \eqref{eq:lapseosc} it follows that $\Lap(\tau)=1/(x^2(\tau)-y^2(\tau))>0$. Thus, in this parametrization, the lapse function $\Lap$ is not equal to unity. Let us now introduce a new evolution parameter $\eta$ by the relation
\begin{equation}
d\eta=\widetilde{N}(\tau)d\tau.
\label{eq:s}
\end{equation}
Under this reparametrization, all previously obtained algebraic relations between the canonical variables that do not explicitly contain the evolution parameter $\tau$, derivatives with respect to it, lapse functions, or their conjugate momenta retain the same form. For the remaining equations, it is necessary to take into account how the expressions transform under a change of the evolution parameter.

Since $\frac{d}{d\tau}=\Lap(\tau)\frac{d}{d\eta}$, the equations of motion \eqref{eq:kjk1} become
\begin{equation}
\Lap(\tau)
\left(\frac{d^2x}{d\eta^2}+x\right)=0,\qquad
\Lap(\tau)\left(\frac{d^2y}{d\eta^2}+y\right)=0,
\end{equation}
or equivalently
\begin{equation}
\frac{d^2x}{d\eta^2}+x=0,\qquad
\frac{d^2y}{d\eta^2}+y=0.
\label{eq:kjk3}
\end{equation}
The resulting equations have the same form as equations \eqref{eq:kjk2}, previously derived in the gauge $\Lap=1$, but here they have been obtained by changing the evolution parameter from $\tau$ to $\eta$.

The general solution of the oscillator equations \eqref{eq:kjk3} is
\begin{equation}
x(\eta)=C_1\cos \eta+C_2\sin \eta,\qquad
y(\eta)=C_3\cos \eta+C_4\sin \eta,
\label{eq:OR}
\end{equation}
where $C_1,C_2,C_3,C_4$ are integration constants.

For the Reissner--Nordström geometry, from \eqref{eq:xibxy} and \eqref{eq:RNdata} it follows that
\begin{equation}
\frac{(x+y)^2}{4}
=M-\frac{(x-y)^2}{4},
\end{equation}
or equivalently
\begin{equation}
x^2+y^2=2M.
\label{eq:RNcircle}
\end{equation}
Note that this relation refers to the particular Reissner--Nordström solution and does not hold in general for the OGO system.

From the expressions for the momenta of the OGO system \eqref{eq:impulsi} and the definition of the evolution parameter $\eta$ in \eqref{eq:s}, we obtain
\begin{equation}
p_x(\eta)=-\ell\frac{dx}{d\eta},
\qquad
p_y(\eta)=\ell\frac{dy}{d\eta}.
\label{eq:impulsi1}
\end{equation}
On the other hand, using \eqref{eq:recover} and \eqref{eq:RNdata}, as well as the previously obtained expressions for the momenta in the parametrization $\eta$, we find
\begin{equation}
P_\Xi
=\frac{p_x+p_y}{x+y}
=-\ell\frac{dx/d\eta-dy/d\eta}{x+y}
=-\ell,
\end{equation}
from which it follows that
\begin{equation}
\frac{dx}{d\eta}-\frac{dy}{d\eta}=x+y.
\label{eq:uslov2}
\end{equation}

Substituting the general solution \eqref{eq:OR} into the obtained conditions \eqref{eq:RNcircle} and \eqref{eq:uslov2}, we obtain
\begin{equation}
C_2=C_3,\qquad
C_4=-C_1,\qquad
C_1^2+C_3^2=2M.
\label{eq:ik1}
\end{equation}
Let
\begin{equation}
C_1=\sqrt{2M}\cos\varphi,\qquad
C_3=\sqrt{2M}\sin\varphi,
\label{eq:ik2}
\end{equation}
where $\varphi$ is a phase constant. Substituting these expressions into \eqref{eq:OR}, together with the previously obtained relations $C_2=C_3$ and $C_4=-C_1$, we find
\begin{equation}
x(\eta)=\sqrt{2M}\cos(\eta-\varphi),\qquad
y(\eta)=-\sqrt{2M}\sin(\eta-\varphi).
\label{eq:xyphi}
\end{equation}
According to \eqref{eq:s}, the evolution parameter $\eta$ is defined up to an arbitrary additive constant. Choosing $\varphi=\pi/4$ in \eqref{eq:ik2} and using \eqref{eq:ik1}, we obtain
\begin{equation}
C_1=C_2=C_3=\sqrt M,\qquad
C_4=-\sqrt M.
\end{equation}
Substituting these values into \eqref{eq:OR}, or equivalently, choosing $\varphi=\pi/4$ in \eqref{eq:xyphi}, we find a particular oscillator solution corresponding to the Reissner--Nordström geometry
\begin{equation}
x(\eta)=\sqrt M(\cos \eta+\sin \eta),\qquad
y(\eta)=\sqrt M(\cos \eta-\sin \eta).
\label{eq:xysol}
\end{equation}

In the interval $0<\eta<\pi/2$, we have $x-y=2\sqrt M\sin \eta>0$ and $x+y=2\sqrt M\cos \eta>0$, which implies that the obtained oscillator solution satisfies the condition $x>|y|$ in \eqref{eq:physicaldomain}. Substituting \eqref{eq:xysol} into the expression for $B$ in \eqref{eq:recover} gives
\begin{equation}
B(\eta)=\frac12(x-y)^2=2M\sin^2\eta,
\label{eq:B}
\end{equation}
so that
\begin{equation}
\frac{d B}{d \eta}
=4M\sin \eta\cos \eta>0,
\label{eq:mono}
\end{equation}
in the stated interval of values of the parameter $\eta$. Therefore, the areal radius $B$ increases monotonically with the evolution parameter $\eta$.

Let us now verify the reconstruction of the original Reissner--Nordström geometry. From \eqref{eq:impulsi1} and  \eqref{eq:xysol}, we obtain
\begin{equation}
p_x=-\ell y,\qquad p_y=-\ell x.
\label{eq:impulsi3}
\end{equation}
Substituting these expressions into \eqref{eq:recover} and using \eqref{eq:RNcircle} and \eqref{eq:B}, and taking into account the assumed positivity of the metric functions and the condition \(F(B)>0\), we obtain
\begin{equation}
A^2=\frac{2M}{B}-1-\frac{Q^2}{B^2}=F(B)
\quad\rightarrow\quad
A=\sqrt{\frac{2M}{B}-1-\frac{Q^2}{B^2}}>0.
\label{eq:RNrec}
\end{equation}
The obtained expression coincides exactly with the metric function $A$ of the Reissner--Nordström geometry in \eqref{eq:mf}, thus confirming its exact reconstruction from the oscillator variables.

Since, under a change of the evolution parameter, the lapse function transforms according to the rule $\Lap(\eta)=\Lap(\tau)\,d\tau/d\eta$, from \eqref{eq:s} it follows that $\Lap(\eta)=1$. Therefore, from \eqref{eq:LC}, using \eqref{eq:uslov2}, \eqref{eq:B}, and \eqref{eq:RNrec}, we obtain
\begin{equation}
N(\eta)
=\frac{x^2-y^2}{A}
=\frac{1}{\sqrt{F(B)}}
\frac{d B}{d \eta}.
\label{eq:Ns}
\end{equation}
In the initial Reissner--Nordström parametrization, we have $B(\tau)=\tau$ according to \eqref{eq:mf}, so that after the reparametrization $\tau(\eta)=B(\eta)$. Returning to the initial evolution parameter $\tau$ then gives
\begin{equation}
N(\tau)
=N(\eta)\frac{d\eta}{d\tau}
=\frac{1}{\sqrt{F(\tau)}}.
\end{equation}
The original lapse function in \eqref{eq:mf} is thus also reproduced, confirming the reconstruction of the complete metric form of the Reissner--Nordström geometry in the T-region.

In addition, using the previously obtained expressions for the momenta \eqref{eq:impulsi3}, from \eqref{eq:oscillator} and \eqref{eq:RNcircle} it follows that
\begin{equation}
E_x=E_y=\ell M,
\end{equation}
so that the Hamiltonian constraint \eqref{eq:COGO} is also satisfied.

\begin{figure}[H]
\centering
\includegraphics[width=0.94\linewidth]
{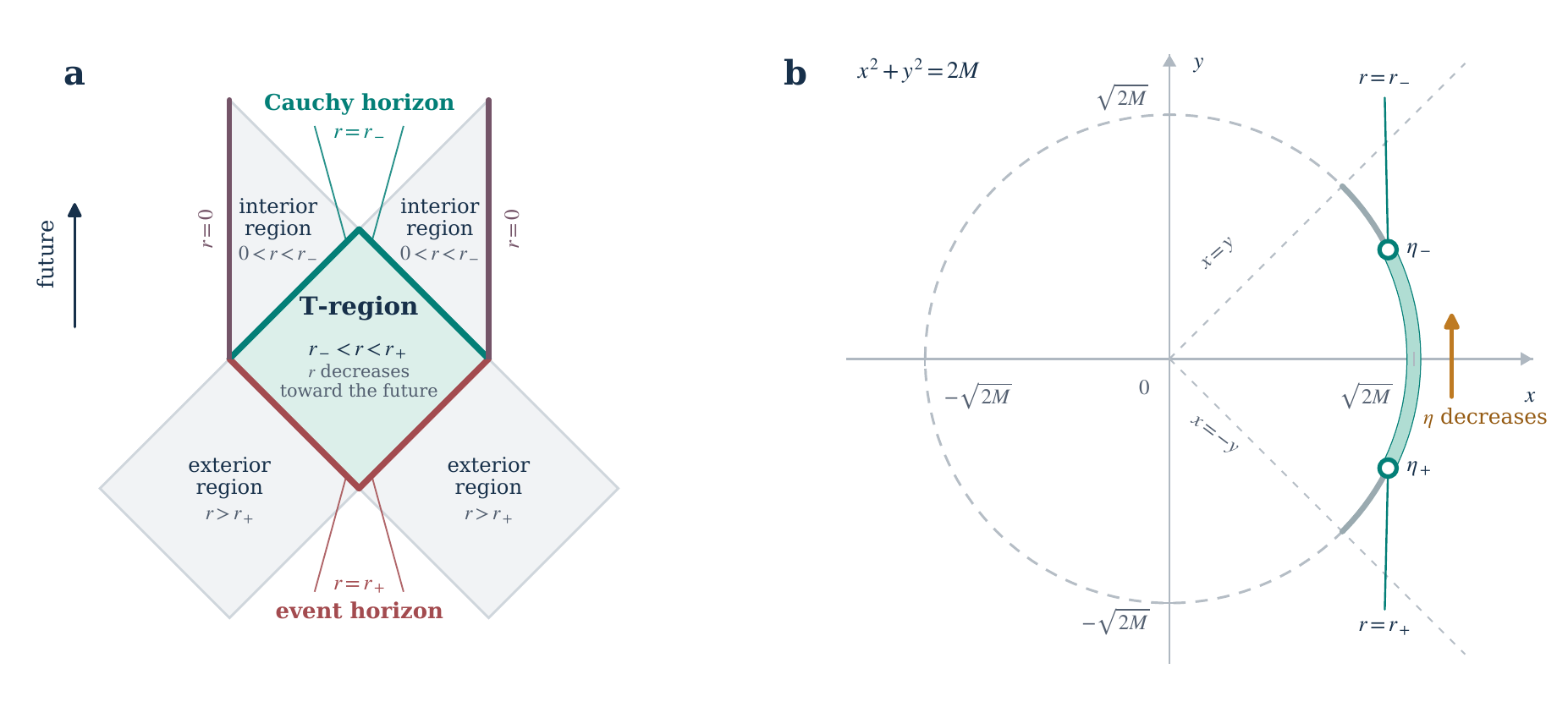}

\caption{\spaceskip=.28em plus .15em minus .1em\looseness=-1 The T-region of the Reissner--Nordstr\"{o}m black hole and its oscillator representation (for $|Q|/M=0.6$). \textbf{a}~Schematic part of the Carter--Penrose diagram with the T-region highlighted. \textbf{b}~Corresponding oscillator trajectory in the configuration plane $(x,y)$. The thick arc corresponds to the interval $\eta_-<\eta<\eta_+$, while the thinner extensions show the remaining parts of the oscillator trajectory in the wider interval $0<\eta<\pi/2$. The endpoints of the thick arc correspond to the horizons $r_-$ and $r_+$. Decreasing the evolution parameter $\eta$ in panel~\textbf{b} corresponds to a decrease in the areal radius and hence to the future direction in the T-region shown in panel~\textbf{a}}

\label{fig:RN_T_osc}
\end{figure}

By \eqref{eq:RNcircle}, the trajectory corresponding to the oscillator solution \eqref{eq:xysol}, \mbox{for $0<\eta<\pi/2$}, represents an arc of a circle of radius $\sqrt{2M}$ in the configuration plane $(x,y)$. For $0<|Q|<M$, the positivity condition for the metric function $A$, together with \eqref{eq:RNrec} and \eqref{eq:rnhorizons}, restricts the considered arc of the oscillator trajectory to the segment determined by the inequality
\begin{equation}
r_-<B(\eta)<r_+.
\label{eq:Tregion}
\end{equation}
Substituting the expression for $B(\eta)$ from \eqref{eq:B} into the previous relation, we obtain a narrower interval of values of the evolution parameter $\eta$, corresponding to the T-region of the Reissner--Nordström black hole
\begin{equation}
0<\eta_-<\eta<\eta_+<\frac{\pi}{2},\qquad
\eta_-=\frac12\arcsin\frac{|Q|}{M},
\qquad
\eta_+=\frac{\pi}{2}
-\frac12\arcsin\frac{|Q|}{M},
\label{eq:sinterval}
\end{equation}
whose width is
\begin{equation}
\Delta \eta=\eta_+-\eta_-
=\arccos\frac{|Q|}{M}.
\label{eq:deltas}
\end{equation}
The same interval of the evolution parameter can also be obtained by directly applying the conditions for regular reconstruction of the metric functions in \eqref{eq:physicaldomain}. For the particular oscillator solution \eqref{eq:xysol}, the first condition $x>|y|$ in \eqref{eq:physicaldomain} is satisfied in the chosen interval $0<\eta<\pi/2$, in which the second condition $p_x+p_y\ne0$ is also satisfied. Using the relations \eqref{eq:impulsi3}, the third condition in \eqref{eq:physicaldomain} reduces to $M^2\sin^2(2\eta)>Q^2$. Since $\sin(2\eta)>0$ in the considered interval, we obtain $\sin(2\eta)>|Q|/M$, from which the interval \eqref{eq:sinterval} again follows. Therefore, the conditions for reconstruction of the metric functions \eqref{eq:physicaldomain}, when applied to the particular Reissner--Nordström solution \eqref{eq:xysol}, determine the same interval of the evolution parameter $\eta$ as the condition \eqref{eq:Tregion}. \looseness=-1 The position of the T-region in a schematic Carter--Penrose diagram and the corresponding segment of the oscillator trajectory are shown in Fig.~\ref{fig:RN_T_osc}.

Note that the charge $Q$, which does not appear explicitly in the oscillator equations \eqref{eq:kjk3}, determines, for a given $M$ and $0<|Q|<M$, the endpoints of the interval $(\eta_-,\eta_+)$ and, as shown by \eqref{eq:RNrec} and \eqref{eq:Ns}, enters the reconstruction of the metric function $A$ and the lapse function $N$. The endpoints of this interval correspond to the horizons $r_-$ and $r_+$, with
\begin{equation}
\lim_{\eta\to \eta_-^+}A^2(\eta)=
\lim_{\eta\to \eta_+^-}A^2(\eta)=0.
\end{equation}
On the other hand, as the horizons are approached from within the T-region, the lapse function $N$ in \eqref{eq:Ns} diverges, that is,
\begin{equation}
\lim_{\eta\to \eta_-^+}N(\eta)=
\lim_{\eta\to \eta_+^-}N(\eta)=+\infty.
\end{equation}
Despite this limiting behavior of the metric functions, neither horizon is a curvature singularity of the Reissner--Nordström spacetime~\cite{Poisson2004}. This is consistent with the finiteness of the Kretschmann scalar~\cite{GarnierBattista2025}
\begin{equation}
\mathcal K(r)=
R_{\mu\nu\rho\sigma}R^{\mu\nu\rho\sigma}
=\frac{48M^2}{r^6}
-\frac{96MQ^2}{r^7}
+\frac{56Q^4}{r^8},
\end{equation}
for $r=r_\pm>0$. According to \eqref{eq:mf}, the Kantowski--Sachs parametrization of the Reissner--Nordström solution requires $F(r)>0$, which, together with \eqref{eq:rnhorizons}, corresponds to the region $r_-<r<r_+$. Therefore, although the horizons are not curvature singularities of spacetime, they represent the boundaries of regularity of the Kantowski--Sachs coordinate representation of the T-region geometry.

Since, according to the initial parametrization \eqref{eq:mf}, $B=\tau$, from \eqref{eq:B} it follows that $\tau=2M\sin^2\eta$. Taking into account \eqref{eq:mono}, the relation between the evolution parameter $\eta$ and the time coordinate $\tau$ is given by
\begin{equation}
d\eta=\frac{d\tau}
{2\sqrt{\tau(2M-\tau)}},
\label{eq:times}
\end{equation}
which represents the explicit form of the reparametrization previously introduced in \eqref{eq:s}.

The proper time interval for an observer moving within the Reissner--Nordström T-region from the outer to the inner horizon along a geodesic worldline with constant spatial coordinates $z,\theta,\varphi$ is obtained from the original Reissner--Nordström metric \eqref{eq:rnmetric}, using expressions \eqref{eq:rnhorizons} for the horizon radii (see also \cite{MakelaRepo1998,CarrollEtAl2009}):
\begin{equation}
\Delta\tau_{\mathrm{prop}}
=-\int_{r_+}^{r_-}
\frac{d r}{\sqrt{F(r)}}
=\int_{r_-}^{r_+}
\frac{r\,d r}
{\sqrt{(r_+-r)(r-r_-)}}
=\pi M.
\label{eq:propertime}
\end{equation}
For fixed $M$, the range of the evolution parameter $\Delta \eta$ in \eqref{eq:deltas} tends to zero as $|Q|\to M^-$, while the proper time interval $\Delta\tau_{\mathrm{prop}}$ in \eqref{eq:propertime} remains equal to $\pi M$. In other words, no matter how close the horizons become to each other in this limiting process, the proper time interval along the chosen worldline remains $\pi M$. However, this limiting case of the nonextremal Reissner--Nordström black hole cannot be identified with the extremal solution itself, for which $|Q|=M$ and $r_-=r_+=M$. In the extremal case, the horizons coincide, forming a single degenerate horizon, so that there is no open T-region between them and the calculation of proper time in the manner described above is no longer applicable.

\section{Domain of Canonical Charge Elimination and a Special Solution Branch}

For $Q\ne0$, the canonical transformation defined by the generating function \eqref{eq:F2} is not defined when $P_\Xi=p_\xi=0$, due to the presence of the term proportional to $1/P_\Xi$. As already noted after \eqref{eq:HTxib}, the momentum $p_\xi$ is constant, so that the condition $p_\xi=0$, if satisfied at the initial moment, remains satisfied throughout the dynamical evolution. To examine the solutions of the system whose dynamics is determined by the Lagrangian $L_Q$ in \eqref{eq:Lxib}, for which $p_\xi=0$, we start from the Hamiltonian constraint \eqref{eq:Cxib} and the expression for the momentum $p_\xi$ in \eqref{eq:M1}, from which, taking into account $b=B>0$ in \eqref{eq:xi}, it follows that
\begin{equation}
p_\xi=0\quad\rightarrow\quad
b=|Q|,\qquad \dot b=0.
\label{eq:branch}
\end{equation}
Thus, on this branch, the areal radius is constant, \(B=b=|Q|\). The equation of motion obtained by varying the Lagrangian \eqref{eq:Lxib} with respect to the variable $\xi$ is already satisfied, since $\dot b=0$ for this branch. Varying the same Lagrangian with respect to the variable $b$ gives the equation of motion
\begin{equation}
\frac{d}{d\tau}
\left(\frac{\dot\xi}{n}\right)
=-\frac{nQ^2}{b^3},
\label{eq:xieom}
\end{equation}
which, in the gauge $n=1$, for the special branch $b=|Q|$ in \eqref{eq:branch}, becomes
\begin{equation}
\ddot\xi=-\frac{1}{|Q|}.
\label{eq:xieom1}
\end{equation}
Note that varying the Lagrangian \eqref{eq:Lxib} with respect to the lapse function \(n\) gives a constraint whose Hamiltonian form is \(\mathcal C_Q\approx0\), given in \eqref{eq:Cxib} and already used in deriving \eqref{eq:branch}.

Since $b=B=|Q|$ in this branch and $n=NA$ according to \eqref{eq:xi}, in the gauge $n=1$ we have $N=1/A$. Therefore, the Kantowski--Sachs metric \eqref{eq:ks} takes the form
\begin{equation}
ds^2=
\underbrace{\left(
-\frac{d\tau^2}{A^2(\tau)}
+A^2(\tau)dz^2
\right)}_{\text{two-dimensional part}}
+
\underbrace{Q^2d\Omega^2}_{\text{spherical part}}.
\label{eq:BR}
\end{equation}
Using \eqref{eq:xi}, \eqref{eq:branch}, and \eqref{eq:xieom1}, we obtain the scalar curvature of the two-dimensional part of this metric
\begin{equation}
{^{(2)}}R
=\frac{d^2(A^2)}{d\tau^2}
=\frac{2}{|Q|}\ddot\xi
=-\frac{2}{Q^2}.
\end{equation}
On this branch, in the gauge $n=1$, this result is equal to the first term in the expression \eqref{eq:scalarcurvature} for the four-dimensional scalar curvature. On the other hand, the spherical part of the metric \eqref{eq:BR} represents the metric of a two-dimensional sphere of radius $|Q|$, with $R_{S^2}=2/Q^2$ as its scalar curvature\footnote{Note that ${^{(4)}}R={^{(2)}}R+R_{S^2}=0$, which is consistent with the fact that the trace of the energy--momentum tensor of the electromagnetic field is zero, as shown in \eqref{eq:tragEM}.}. In this case, the four-dimensional geometry locally has the structure $\mathrm{AdS}_2\times S^2$, which corresponds to the Bertotti--Robinson solution of the Einstein--Maxwell equations \cite{GriffithsPodolsky2009,Bertotti1959}.

This special branch differs from the nonextremal Reissner--Nordström solution in the T-region for which, according to \eqref{eq:RNdata}, we have $p_\xi=-\ell\ne0$. For $0<|Q|<M$, it follows from \eqref{eq:rnhorizons} that $r_-<|Q|<r_+$, which means that $|Q|$ is a possible value of the radial coordinate $r$, that is, of the areal radius $B=b=r$ within the Reissner--Nordström T-region. However, the canonical transformation \eqref{eq:cantrans} remains regular at this value of the radius, since $p_\xi\ne0$ for the particular Reissner--Nordström solution. Its irregularity is associated with the condition \(p_\xi=0\), rather than with the value of the radius \(b=|Q|\) itself.

Therefore, the OGO representation obtained for the Einstein--Maxwell system with the Kantowski--Sachs metric \eqref{eq:ks} is valid in the sector $p_\xi\ne0$, subject to the conditions for regular reconstruction of the metric functions in \eqref{eq:physicaldomain}, while the special Bertotti--Robinson solution branch is not covered by the canonical transformation \eqref{eq:cantrans}.

\section{Mass Function of the Model}

We will now show how the mass $M$ of the Reissner--Nordström black hole can be expressed in terms of the metric functions of the Kantowski--Sachs geometry. For the particular Reissner--Nordström solution, in the parametrization $\tau=r$, it follows from \eqref{eq:rnhorizons} and \eqref{eq:mf} that $B=\tau$, $\dot B=1$, and  $N^{-2}=F(B)$, where $F(B)=-f(B)=2M/B-1-Q^2/B^2$. From these relations, we obtain
\begin{equation}
M=\frac B2\left(
1+\frac{\dot B^2}{N^2}
+\frac{Q^2}{B^2}
\right).
\label{eq:masa}
\end{equation}
This expression motivates the introduction of a mass function on the phase space of the Einstein--Maxwell system under consideration at fixed charge $Q$, described by the canonical variables $(n,\xi,b;p_n,p_\xi,p_b)$ introduced in \eqref{eq:xi} and \eqref{eq:M1}. Recall that, according to \eqref{eq:xi}, we have $b=B$, $A^2=2\xi/b$, and $n=NA$, while, according to \eqref{eq:M1}, the momentum conjugate to the variable $\xi$ is $p_\xi=-\ell\dot b/n$. Thus,
\begin{equation}
\frac{\dot b^2}{N^2}
=\frac{A^2p_\xi^2}{\ell^2}
=\frac{2\xi p_\xi^2}{b\ell^2}.
\end{equation}
Substituting into \eqref{eq:masa}, we obtain the expression that we adopt as the definition of the mass function on the phase space of the model
\begin{equation}
\mathcal M(n,\xi,b;p_n,p_\xi,p_b)
=\frac b2+\frac{\xi p_\xi^2}{\ell^2}
+\frac{Q^2}{2b}.
\label{eq:massdef}
\end{equation}
As expected, direct substitution of $\xi=M-b/2-Q^2/(2b)$ and $p_\xi=-\ell$ from \eqref{eq:RNdata} into the previous expression yields $\mathcal M=M$. Notice also that the mass function $\mathcal M$ depends neither on the lapse function $n$ nor on its conjugate momentum $p_n$ and can be identically written in the form
\begin{equation}
\mathcal M=|Q|+\frac{(b-|Q|)^2}{2b}
+\frac{\xi p_\xi^2}{\ell^2}.
\end{equation}
Since $b>0$ and $\xi>0$, it follows that $\mathcal M>|Q|$ in the sector $p_\xi\ne0$. On the other hand, for the special solution branch $p_\xi=0$ and $b=|Q|$, considered in \eqref{eq:branch}, we obtain $\mathcal M=|Q|$, which does not imply that this branch can be identified with the extremal Reissner--Nordström geometry\footnote{The Bertotti--Robinson geometry can be obtained locally from the geometry of the nonextremal Reissner--Nordstr\"om T-region by taking the limit $|Q|\to M^{-}$ at fixed $M$ and with an appropriate rescaling of the coordinates (see \cite{CarrollEtAl2009}).}.

Let us now examine whether the mass function $\mathcal M(n,\xi,b;p_n,p_\xi,p_b)$ is an integral of motion. The Poisson bracket of the function $\mathcal M$ and the function $\mathcal C_Q$ from the Hamiltonian constraint \eqref{eq:Cxib} is
\begin{equation}
\{\mathcal M,\mathcal C_Q\}
=-\frac{p_\xi^2p_b}{\ell^3}
-\frac{p_\xi}{2\ell}
\left(1-\frac{Q^2}{b^2}\right)
=\frac{p_\xi}{\ell^2}\mathcal C_Q
\approx0.
\label{eq:massweak}
\end{equation}
Since the mass function $\mathcal M$ does not explicitly depend on the evolution parameter $\tau$ and $\{\mathcal M,n\}=\{\mathcal M,p_n\}=0$, using the total Hamiltonian $H_T$ from \eqref{eq:HTxib} we obtain
\begin{equation}
\begin{aligned}
\frac{d\mathcal M}{d\tau}
&=\{\mathcal M,H_T\}
+\frac{\partial\mathcal M}{\partial\tau}\\
&=n\{\mathcal M,\mathcal C_Q\}
+\lambda_n\{\mathcal M,p_n\}
=n\{\mathcal M,\mathcal C_Q\}\approx0.
\end{aligned}
\end{equation}

Therefore, the mass function $\mathcal M$ in \eqref{eq:massdef} is an integral of motion of the system under consideration on the hypersurface defined by the Hamiltonian constraint $\mathcal C_Q\approx0$ in \eqref{eq:Cxib}. Furthermore, it is possible to construct a function that has the same value as the function $\mathcal M$ at every point of this hypersurface, but whose Poisson bracket with $\mathcal C_Q$ is identically zero. Let us define
\begin{equation}
\mathcal M_D=
\mathcal M+\frac b\ell\mathcal C_Q.
\label{eq:MD}
\end{equation}
Then,
\begin{equation}
\{\mathcal M_D,\mathcal C_Q\}
=\{\mathcal M,\mathcal C_Q\}
+\frac1\ell\{b,\mathcal C_Q\}
\mathcal C_Q
=\frac{p_\xi}{\ell^2}\mathcal C_Q
-\frac{p_\xi}{\ell^2}\mathcal C_Q=0.
\label{eq:PZ}
\end{equation}
Therefore, $\mathcal M_D$ represents the sought strongly commuting extension of the mass function $\mathcal M$. Since $\{\mathcal M_D,\mathcal C_Q\}=0$, the function $\mathcal M_D$ does not explicitly depend on the evolution parameter $\tau$, and $\{\mathcal M_D,n\}=\{\mathcal M_D,p_n\}=0$, using \eqref{eq:HTxib} we obtain
\begin{equation}
\begin{aligned}
\frac{d\mathcal M_D}{d\tau}
&=\{\mathcal M_D,H_T\}
+\frac{\partial\mathcal M_D}{\partial\tau}\\
&=n\{\mathcal M_D,\mathcal C_Q\}
+\lambda_n\{\mathcal M_D,p_n\}
=0,
\end{aligned}
\end{equation}
that is, for the total Hamiltonian $H_T$ given in \eqref{eq:HTxib}, $\mathcal M_D$ is an integral of motion throughout the chosen domain of the six-dimensional phase space.

Substituting $\mathcal M$ from \eqref{eq:massdef} and $\mathcal C_Q$ from \eqref{eq:Cxib} into \eqref{eq:MD}, and then applying the canonical transformation \eqref{eq:cantrans}, we obtain
\begin{equation}
\mathcal M_D
=\mathcal M+\frac b\ell\mathcal C_Q
=\frac{\xi p_\xi^2-bp_\xi p_b}
{\ell^2}+\frac{Q^2}{b}
=\frac{P_\Xi}{\ell^2}
\left(\Xi P_\Xi-bP_b\right).
\label{eq:massstrong}
\end{equation}
Note that the transition to the new canonical variables gives an expression for the mass function $\mathcal M_D$ that does not depend explicitly on the charge $Q$ (compare with the corresponding expression for the mass in the 
Einstein--Maxwell model with a cosmological constant~\cite{SanoYokokura}).

Let us now express $\mathcal M_D$ in the oscillator variables. From the canonical transformation defined by \eqref{eq:xibxy}, \eqref{eq:lapseosc}, and \eqref{eq:oscpxpy}, we obtain the relations
\begin{equation}
P_\Xi=\frac{p_x+p_y}{x+y}
-\frac{2\Lap p_{\Lap}}{(x+y)^2},\quad
P_b=\frac{p_x-p_y}{2(x-y)}
-\frac{\Lap p_{\Lap}}{(x-y)^2},\quad
\Xi P_\Xi-bP_b=\frac{xp_y+yp_x}{2}.
\label{eq:oscinverse}
\end{equation}
Substituting into \eqref{eq:massstrong} gives
\begin{equation}
\mathcal M_D(\Lap,x,y;p_{\Lap},p_x,p_y)
=\frac{xp_y+yp_x}{2\ell^2}
\left(
\frac{p_x+p_y}{x+y}
-\frac{2\Lap p_{\Lap}}{(x+y)^2}
\right).
\label{eq:massosc}
\end{equation}
For the particular oscillator solution \eqref{eq:xysol}, corresponding to the Reissner--Nordström geometry, we have $p_{\Lap}=0$. Substituting the relations for the momenta $p_x=-\ell y$ and $p_y=-\ell x$ from \eqref{eq:impulsi3} into \eqref{eq:massosc}, and using \eqref{eq:RNcircle}, we obtain
\begin{equation}
\mathcal M_D
=\frac{x^2+y^2}{2}=M.
\end{equation}
The mass function $\mathcal M_D$, expressed in oscillator variables, reproduces the mass $M$ of the Reissner--Nordström black hole.

Let us now determine the Poisson bracket of the mass function $\mathcal M_D$ in \eqref{eq:massosc} and the function $\mathcal C_{\mathrm{OGO}}$ from the Hamiltonian constraint \eqref{eq:COGO} of the oscillator system. Direct calculation yields
\begin{equation}
\{\mathcal M_D,\mathcal C_{\mathrm{OGO}}\}
=-\frac{xp_y+yp_x}{\ell^2(x+y)^2}\mathcal C_{\mathrm{OGO}}
-\frac{2\Lap(xp_y+yp_x)(p_x-p_y)}
{\ell^3(x+y)^3}p_{\Lap}
\approx 0,
\label{eq:PZOGO}
\end{equation}
where the weak equality holds on the common constraint surface defined by $p_{\Lap}\approx0$ and $\mathcal C_{\mathrm{OGO}}\approx0$.
Since the mass function $\mathcal M_D$ in \eqref{eq:massosc} does not explicitly depend on the evolution parameter $\tau$, using the total Hamiltonian $H_T$ from \eqref{eq:COGO} and relation \eqref{eq:PZOGO}, we obtain
\begin{equation}
\begin{aligned}
\frac{d\mathcal M_D}{d\tau}
&=\{\mathcal M_D,H_T\}
+\frac{\partial\mathcal M_D}{\partial\tau}\\
&=\Lap\{\mathcal M_D,\mathcal C_{\mathrm{OGO}}\}
+\{\mathcal M_D,\Lap\}\mathcal C_{\mathrm{OGO}}
+\lambda_{\Lap}\{\mathcal M_D,p_{\Lap}\}\\
&=-\frac{(xp_y+yp_x)p_{\Lap}}{\ell^2(x+y)^2}
\left(
\lambda_{\Lap}
+\frac{2\Lap^2(p_x-p_y)}{\ell(x+y)}
\right)\approx0,
\end{aligned}
\end{equation}
where the primary constraint $p_{\Lap}\approx0$ is sufficient for the weak equality to hold. Therefore, the mass function $\mathcal M_D$, expressed in the oscillator canonical variables, represents an integral of motion for every physically allowed solution of the model under consideration.

\section{Dimension of the Reduced Phase Space and Physical Interpretation}

As already emphasized in Section 3, for fixed charge $Q$ and a fixed auxiliary integration interval of length $\ell$, after the elimination of the electromagnetic variable $\Phi$ by the Routh transformation \eqref{eq:routh}, the dynamics of the spherically symmetric homogeneous Kantowski--Sachs model with the metric \eqref{eq:ks} is described in the six-dimensional phase space of the canonical variables $(N,A,B;p_N,p_A,p_B)$. The two first-class Dirac constraints, the primary constraint $p_N\approx0$ and the Hamiltonian constraint $\mathcal C_{AB}\approx0$, reduce the number of independent phase space coordinates by two, and the appropriate choice of gauge reduces it by two more. Therefore, in the regular sector, the reduced phase space of the model is locally two-dimensional. Under the canonical transformation to the oscillator variables $(\Lap,x,y;p_{\Lap},p_x,p_y)$, within the domain of validity of the transformation under consideration, the dimension of the phase space remains unchanged, while the primary constraint $p_{\Lap}\approx0$, the Hamiltonian constraint \eqref{eq:COGO}, and the corresponding gauge freedom ensure that the reduced phase space also remains locally two-dimensional. The two-dimensionality of the reduced phase space corresponds to a canonical pair consisting of one generalized coordinate and its conjugate momentum, that is, to one physical degree of freedom of the model. 

On the other hand, a system of two physically independent harmonic oscillators would have two canonical pairs, for example, $(x,p_x)$ and $(y,p_y)$, a corresponding four-dimensional physical phase space, and two physical degrees of freedom. Thus, the oscillators of the OGO system under consideration, although dynamically uncoupled, do not represent two independent physical oscillators. Furthermore, they cannot be interpreted as local propagating gravitational or electromagnetic modes, since no such modes exist in spherically symmetric electrovacuum theory (see Ref.~\cite{Kuchar} for the vacuum case and Appendix~B of Ref.~\cite{Louko} for the Einstein--Maxwell case). Therefore, the derived two-oscillator representation actually describes a model with only one physical degree of freedom. Let us now examine the possibility of explicitly determining the canonical pair corresponding to this degree of freedom.

Let us define the quantity
\begin{equation}
P_{\mathcal M}=-\frac{\ell^2}{P_\Xi},
\qquad P_\Xi\ne0.
\label{eq:massmomentum}
\end{equation}
Then the Poisson bracket of the mass function $\mathcal M_D$ from \eqref{eq:massstrong} and the newly introduced quantity $P_{\mathcal M}$ is
\begin{equation}
\{\mathcal M_D,P_{\mathcal M}\}
=\frac{\ell^2}{P_\Xi^2}
\frac{\partial\mathcal M_D}{\partial\Xi}
=1.
\label{eq:masscanonicalpair}
\end{equation}
Furthermore,
\begin{equation}
\begin{aligned}
\{\mathcal M_D,\mathcal C_0\}&=0,
\qquad
\{P_{\mathcal M},\mathcal C_0\}&=0,\\
\{\mathcal M_D,P_n\}&=0,
\qquad
\{P_{\mathcal M},P_n\}&=0,
\end{aligned}
\label{eq:massobservables}
\end{equation}
where the function $\mathcal C_0$ is given by \eqref{eq:Cfree}. Taking into account the relation \eqref{eq:masscanonicalpair} and the strong commutation with both Dirac constraints according to \eqref{eq:massobservables}, the quantities $\mathcal M_D$ and $P_{\mathcal M}$ form the desired local canonical pair $(\mathcal M_D,P_{\mathcal M})$ on the reduced phase space of the model, corresponding to its only physical degree of freedom. In this canonical pair, the mass function $\mathcal M_D$ plays the role of a generalized coordinate, and $P_{\mathcal M}$ that of its conjugate momentum. Since, according to \eqref{eq:Cfree}, $H_T=n\mathcal C_0+\lambda_n P_n$, the functions $\mathcal M_D$ and $P_{\mathcal M}$ do not depend explicitly on the parameter $\tau$, and $\{\mathcal M_D,n\}=\{P_{\mathcal M},n\}=0$, we have
\begin{equation}
\begin{aligned}
\frac{d\mathcal M_D}{d\tau}
&=\{\mathcal M_D,H_T\}
+\frac{\partial\mathcal M_D}{\partial\tau}\\
&=n\{\mathcal M_D,\mathcal C_0\}
+\lambda_n\{\mathcal M_D,P_n\}\\
&=0,
\end{aligned}
\qquad
\begin{aligned}
\frac{dP_{\mathcal M}}{d\tau}
&=\{P_{\mathcal M},H_T\}
+\frac{\partial P_{\mathcal M}}{\partial\tau}\\
&=n\{P_{\mathcal M},\mathcal C_0\}
+\lambda_n\{P_{\mathcal M},P_n\}\\
&=0.
\end{aligned}
\end{equation}
Therefore, both quantities are integrals of motion. 

The mass function $\mathcal M_D$ in oscillator variables is given by \eqref{eq:massosc}, while from \eqref{eq:oscinverse} and \eqref{eq:massmomentum} we obtain
\begin{equation}
P_{\mathcal M}(\Lap,x,y;p_{\Lap},p_x,p_y)=-\frac{\ell^2}{
\displaystyle\frac{p_x+p_y}{x+y}
-\displaystyle\frac{2\Lap p_{\Lap}}{(x+y)^2}}.
\end{equation}
Let us now examine the commutation of the quantities $\mathcal M_D$ and $P_{\mathcal M}$, expressed in the oscillator canonical variables $(\Lap,x,y;p_{\Lap},p_x,p_y)$, with the Dirac constraints $p_{\Lap}\approx0$ and $\mathcal C_{\mathrm{OGO}}\approx0$ from \eqref{eq:impulsi} and \eqref{eq:COGO}, respectively. In addition to expression \eqref{eq:PZOGO}, direct calculation yields the following relations:
\begin{equation}
\begin{gathered}
\{P_{\mathcal M},\mathcal C_{\mathrm{OGO}}\}
=-\frac{2P_{\mathcal M}^{2}}{\ell^2(x+y)^2}
\mathcal C_{\mathrm{OGO}}
-\frac{4\Lap P_{\mathcal M}^{2}(p_x-p_y)}
{\ell^3(x+y)^3}p_{\Lap}\approx0,\\[6pt]
\{\mathcal M_D,p_{\Lap}\}
=-\frac{xp_y+yp_x}{\ell^2(x+y)^2}
p_{\Lap}\approx0,
\qquad
\{P_{\mathcal M},p_{\Lap}\}
=-\frac{2P_{\mathcal M}^{2}}{\ell^2(x+y)^2}
p_{\Lap}\approx0.
\end{gathered}
\end{equation}
The weak equalities in the previous expressions hold on the common constraint surface defined by $p_{\Lap}\approx0$ and $\mathcal C_{\mathrm{OGO}}\approx0$. Therefore, taking into account also \eqref{eq:PZOGO}, in contrast to the strong commutation established in \eqref{eq:massobservables}, the quantities $\mathcal M_D$ and $P_{\mathcal M}$ in the oscillator representation weakly commute with both Dirac constraints of the OGO system. It should be borne in mind that the transition from strong to weak commutation is not a consequence of the change of canonical variables itself, but of the redefinition of the functions expressing the constraints.

In the previous section, it was shown that the mass function $\mathcal M_D$ for the oscillator solution \eqref{eq:xysol} reproduces the mass $M$ of the Reissner--Nordström black hole. Let us now examine the physical meaning of its conjugate momentum $P_{\mathcal M}$. From \eqref{eq:xi}, \eqref{eq:M1}, \eqref{eq:cantrans}, and \eqref{eq:massmomentum}, we obtain
\begin{equation}
P_{\mathcal M}
=\frac{\ell NA}{\dot B}.
\label{eq:massmomentumgeom}
\end{equation}
It follows from the previous relation and \eqref{eq:ks} that under the rescaling of the coordinate $z\to z'=\lambda z$ ($\lambda=\mathrm{const.}>0$), while preserving the same integration domain ($\ell'=\lambda\ell$), the product $\ell A$ remains unchanged, and hence so does the quantity $P_{\mathcal M}$. On the other hand, for unchanged metric functions, the quantity $P_{\mathcal M}$ depends on the length $\ell$ of the auxiliary integration interval.

On the hypersurface defined by the Hamiltonian constraint $\mathcal C_Q\approx0$ in \eqref{eq:Cxib}, we have $\mathcal M_D=\mathcal M$ according to \eqref{eq:MD}. From the definition of the mass function \eqref{eq:massdef}, it then follows that
\begin{equation}
\frac{\dot B^2}{N^2}
=\frac{2\mathcal M_D}{B}-1-\frac{Q^2}{B^2}
\equiv F_{\mathcal M_D}(B).
\end{equation}
Since, according to \eqref{eq:massmomentum} and \eqref{eq:massmomentumgeom}, $\dot B\ne0$ in the sector $P_\Xi\ne0$ under consideration, the areal radius $B$ can be introduced as a time coordinate. Using \eqref{eq:massmomentumgeom} and the previously obtained expression for $\dot B^2/N^2$, the Kantowski--Sachs metric \eqref{eq:ks} can then be written in the form
\begin{equation}
ds^2=-\frac{dB^2}{F_{\mathcal M_D}(B)}
+\frac{P_{\mathcal M}^2}{\ell^2}
F_{\mathcal M_D}(B)dz^2
+B^2d\Omega^2.
\label{eq:masspairmetric}
\end{equation}
The substitution $z=(\ell/P_{\mathcal M})t$, together with the identifications $B=r$ and $\mathcal M_D=M$, reproduces the standard form of the Reissner--Nordström metric \eqref{eq:rnmetric} in the T-region, with the interval $\Delta z=\ell>0$ corresponding to the interval $\Delta t=P_{\mathcal M}$, whose width is $|P_{\mathcal M}|$. On the other hand, on the spatial hypersurface $\tau=\mathrm{const.}$, at fixed values of the angular coordinates $\theta$ and $\varphi$, it follows from \eqref{eq:masspairmetric} that, for the interval $\Delta z=\ell$, $\Delta s=\sqrt{F_{\mathcal M_D}(B)}\,|P_{\mathcal M}|$. In this way, the physical meaning of the momentum $P_{\mathcal M}$ conjugate to the mass function $\mathcal M_D$ can be related to the spacelike interval along the coordinate $t$ of the Reissner--Nordström metric in the T-region, as well as to the distance $\Delta s$ on the spatial hypersurface. For the particular oscillator solution considered in Section 6.2, it follows from \eqref{eq:RNdata} and \eqref{eq:massmomentum} that $P_{\mathcal M}=\ell$, which is consistent with the initial choice $z=t$. Bearing in mind that the coordinate interval of length $\ell$ was introduced as an auxiliary integration domain, a more complete physical interpretation of the generalized momentum $P_{\mathcal M}$ would require a separate analysis of the corresponding boundary conditions.

Therefore, at fixed charge $Q$ and for a fixed auxiliary integration interval of length $\ell$, in the regular sector of the phase space of the model under consideration, its only physical degree of freedom corresponds to a local canonical pair consisting of the mass function $\mathcal M_D$ and its conjugate momentum $P_{\mathcal M}$. In this context, mass and charge manifest themselves in different ways in the particular oscillator representation of the model: the mass determines the radius of the circle representing the oscillator trajectory \eqref{eq:RNcircle}, while the charge, for a given mass, determines the segment of that trajectory corresponding to the T-region, according to \eqref{eq:sinterval}.

\section{Conclusion}

Starting from the Einstein--Maxwell action with the corresponding boundary terms, we derived the Lagrangian of the homogeneous Kantowski--Sachs model for the T-region of the Reissner--Nordström black hole at fixed charge $Q$, given by equation \eqref{eq:LQ}. The canonical analysis was carried out in the six-dimensional phase space, taking into account the first-class Dirac constraints. It was shown that in the sector $p_\xi\ne0$, the non-point canonical transformation \eqref{eq:cantrans} reduces the Hamiltonian constraint \eqref{eq:Cxib} to the form \eqref{eq:Cfree}, which does not depend explicitly on the charge $Q$. A further point transformation and a redefinition of the lapse function yielded the Lagrangian \eqref{eq:LOGO} and the Hamiltonian constraint \eqref{eq:COGO} of the OGO system. In the gauge $\widetilde N=1$, its equations of motion describe two uncoupled harmonic oscillators of equal frequencies, while the Hamiltonian constraint requires their energies to be equal. According to \eqref{eq:GT}, the original and transformed Hamiltonian actions differ by a boundary term, which must be taken into account when comparing the corresponding variational problems.

For the particular oscillator solution \eqref{eq:xysol}, the exact reconstruction of the original metric functions of the Reissner--Nordström geometry was confirmed. The segment of the oscillator trajectory corresponding to the T-region of the black hole, that is, to the interval of the evolution parameter \eqref{eq:sinterval}, was also determined. Although the charge $Q$ does not appear explicitly in the Hamiltonian constraint \eqref{eq:COGO} of the OGO system, it remains present in the relations \eqref{eq:recover} for the reconstruction of the metric functions and in the conditions \eqref{eq:physicaldomain} that determine the domain of their regular reconstruction. It was also shown that the special solution branch \eqref{eq:branch}, with $p_\xi=0$, excluded from the canonical transformation under consideration for $Q\ne0$, locally corresponds to the Bertotti--Robinson geometry. Expression \eqref{eq:massdef} defines the mass function $\mathcal M$, which represents an integral of motion on the surface of the Hamiltonian constraint from \eqref{eq:Cxib}. Its extension $\mathcal M_D$, given by expression \eqref{eq:MD}, and the corresponding conjugate generalized momentum $P_{\mathcal M}$, given by expression \eqref{eq:massmomentum}, were also constructed, both of which strongly commute with $p_n$ from \eqref{eq:M1} and $\mathcal C_Q$ from \eqref{eq:Cxib}. For the total Hamiltonian \eqref{eq:HTxib}, the quantities $\mathcal M_D$ and $P_{\mathcal M}$ are integrals of motion throughout the chosen domain of the six-dimensional phase space. It was shown that the mass function $\mathcal M_D$, expressed in oscillator variables \eqref{eq:massosc}, reproduces the mass parameter $M$ of the Reissner--Nordström solution.

In the regular sector of the phase space of the model, after reduction with respect to the first-class Dirac constraints and the corresponding gauge freedom, the reduced phase space is locally two-dimensional, so the two oscillators of the OGO system do not represent two independent physical oscillators. Furthermore, they cannot be interpreted as local propagating modes of the gravitational or electromagnetic field. In the sector $P_\Xi\ne0$, it was shown that the quantities $\mathcal M_D$ and $P_{\mathcal M}$ form a local canonical pair corresponding to the only physical degree of freedom of the model at fixed charge $Q$ and for a fixed auxiliary integration interval of length $\ell$. The physical meaning of the generalized momentum $P_{\mathcal M}$ was related to the interval along the coordinate $t$ of the Reissner--Nordström metric through the relation $P_{\mathcal M}=\Delta t$, as well as to the corresponding distance on a spatial hypersurface. A more complete physical interpretation of this generalized momentum requires an analysis of the corresponding boundary conditions. For the particular oscillator solution considered in Section 6.2, the mass $M$ determines the radius of the circle, while the charge $Q$, for a given mass, determines its arc corresponding to the T-region. The derived oscillator representation provides a classical canonical description with a clearly defined domain of validity. Its standard quantum, $p$-adic or adelic generalization in future studies will require a separate analysis of the canonical transformations, boundary terms, and the corresponding quantization procedure.

\section*{Acknowledgments}

The research presented in this paper was partially funded by the Ministry of Science, Technological Development and Innovation of the Republic of Serbia under Grant Nos. 451-03-34/2026-03/200130 (D. Radovančević) and 451-03-34/2026-03/200124 (Lj. Nešić).

\begin{flushright}
\textit{In memory of Sir Patrick Stewart (1940--2026)}
\end{flushright}

\end{document}